\documentclass[sigconf]{acmart}
\AtBeginDocument{
  }

\copyrightyear{2027}
\acmYear{2027}
\setcopyright{cc}
\setcctype{by}
\acmConference[IUI '27]{32nd International Conference on Intelligent User Interfaces}{February 08--11, 2027}{Helsinki, Finland}
\acmBooktitle{32nd International Conference on Intelligent User Interfaces (IUI '27), February 08--11, 2027, Helsinki, Finland}
\acmDOI{10.1145/3817122.3872905}
\acmISBN{979-8-4007-2765-8/2027/02}

\begin{document}

\title{From Push to Pull: Rethinking Explanation Delivery in Automated Driving}

\author{Jan Hilbert}
\authornote{Corresponding author.}
\authornote{Both authors contributed equally to this research.}
\email{jan.hilbert@uni-leipzig.de}
\orcid{0009-0009-0028-8407}
\affiliation{
  \institution{ScaDS.AI, Leipzig University}
  \city{Leipzig}
  \country{Germany}
}

\author{Celine Conzen}
\authornotemark[2]
\email{celine.conzen@uni-leipzig.de}
\orcid{0009-0004-2835-9848}
\affiliation{
  \institution{ScaDS.AI, Leipzig University}
  \city{Leipzig}
  \country{Germany}
}

\author{Philipp Wintersberger}
\email{philipp.wintersberger@it-u.at}
\orcid{0000-0001-9287-3770}
\affiliation{
    \institution{Intelligent User Interfaces Group, Interdisciplinary Transformation University}
    \city{Linz}
    \country{Austria}
}

\author{Patrick Ebel}
\email{patrick.ebel@hpi.de}
\orcid{0000-0002-4437-2821}
\affiliation{
  \institution{Hasso Plattner Institute, University of Potsdam}
  \city{Potsdam}
  \country{Germany}}

\begin{abstract}

Explanations in automated driving can increase user trust and system understanding. 
However, to be effective, rather than interrupting, explanations must be delivered at the right time. Accordingly, most research asks when to \textit{push} explanations to the user. However, this leaves a more fundamental question open: Should the vehicle decide when to explain, or should users \textit{pull} explanations when needed? To answer this question, we conduct a within-subjects study ($N = 29$) in a fully automated driving scenario, comparing no explanations to multimodal \textit{push} explanations and \textit{pull} explanations requested via the center-stack touchscreen.

Both strategies improve system understanding without increasing workload, but only \textit{pull} explanations increase trust. These effects generalize across users, with moderation by openness and age. Participants further perceived \textit{pull} explanations as less intrusive yet reassuring.

As automated vehicles are already being deployed, \textit{pull} explanations are both the more effective and the more readily implementable design choice for real-world in-vehicle interfaces.

\end{abstract}



\begin{teaserfigure}
\centering
 \includegraphics[width=\textwidth]{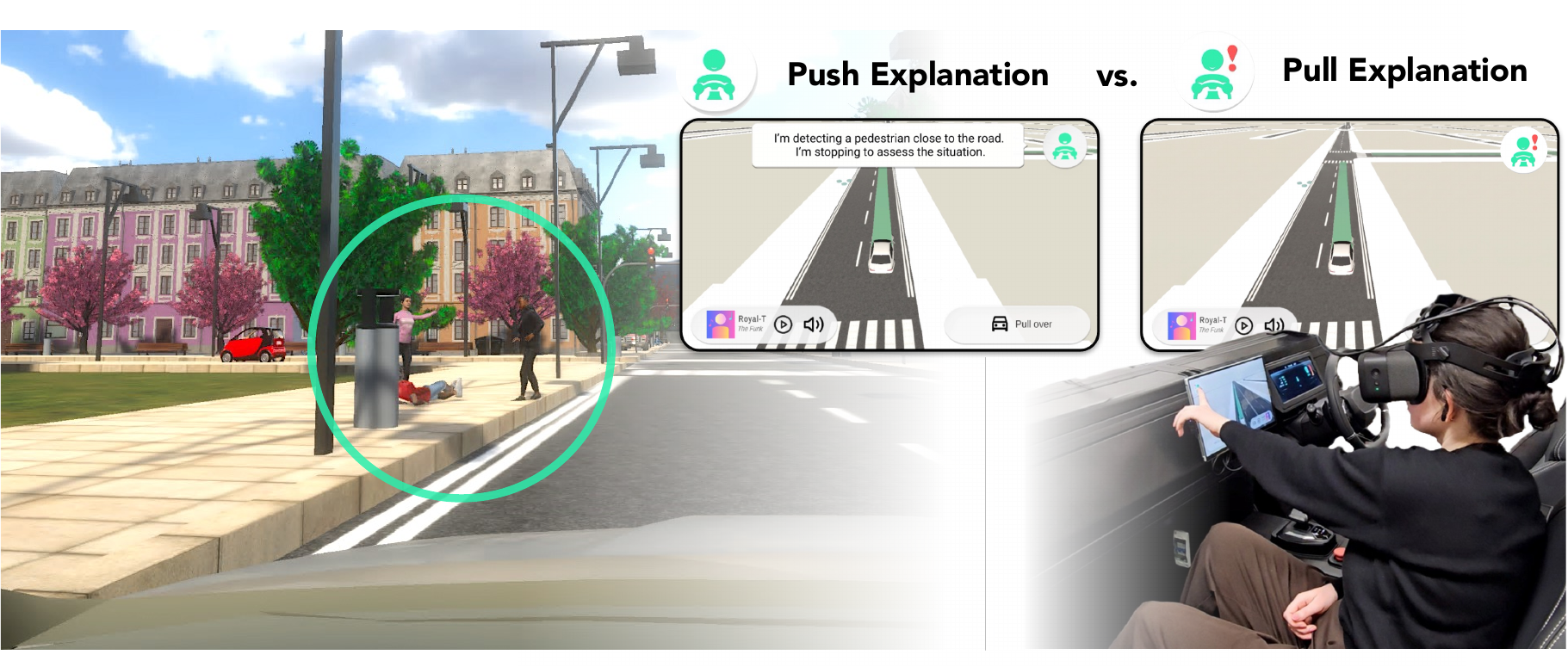}
  \label{fig:teaser}
      \caption{Who should decide if an explanation is needed? To answer this question, we design an intelligent in-vehicle information system that delivers multimodal explanations of the vehicle's driving behavior, and compare system-initiated \textit{push} explanations with user-requested \textit{pull} explanations in a mixed-reality driving simulator study of fully automated driving.}
      \Description{A green circle highlights pedestrians near the curb in a simulated street scene. Two screenshots show the in-vehicle display. The push display shows a message explaining that the vehicle is stopping to assess a pedestrian near the road. The pull display shows an exclamation mark on the assistant icon, indicating that an explanation is available. A participant wearing an MR headset reaches toward the simulator's touchscreen.}
\end{teaserfigure}

\maketitle

\section{Introduction}

Trust is a central topic in research on fully automated vehicles~\cite{molnar_understanding_2018,zhang_trust_2023}. Even without vehicle control, trust is essential to users' willingness to adopt fully automated vehicles~\cite{choi_investigating_2015}, and system transparency plays a key role in building this trust in applications like robotaxis~\cite{liu_understanding_2025}.
Explanations of driving behavior can increase system understanding and subsequently trust in automated driving systems~\cite{wintersberger_explainable_2020, naujoks2019towards}.
Consequently, research attention has shifted to the question of when explanations should be delivered, that is, when they should be \textit{pushed} to the occupant~\cite{tekkesinoglu_advancing_2025, kim_what_2023}.
These approaches try to predict the need for an explanation based on the automation's status, the driving context, and even the occupant's physiological data~\cite{kim_what_2023, kou_when_2026, zhang_what_2021}. While potentially valuable, they are all based on the assumption that the vehicle should decide when an explanation is needed.
This assumption is consequential because delivering an explanation has a cost. Decision-theoretic work on alerting weighs the expected benefit of the conveyed information against the expected cost of interrupting the user~\cite{horvitz2013attention}. This cost has two components: the immediate cognitive cost of the distraction and the disruption of the activity the user is currently engaged in. An alert is therefore only warranted when its expected benefit exceeds this cost~\cite{horvitz2013attention}.
\textit{Pushing} explanations is therefore a bet on the system's ability to estimate two quantities: (1) the user's current interruptibility and (2) the benefit the user would derive from the information. Both quantities depend on latent individual characteristics and the user's perception of the current situation, neither of which is accessible to the vehicle. This applies especially to fully automated driving (SAE Level 5~\cite{international_sae_2021}), where occupants may work, rest, or even sleep.
We argue that the delivery of explanations in automated vehicles has largely been designed as if this decision-theoretic analysis were negligible.
This matters because mistimed and non-beneficial explanations are not merely useless: they risk a cry-wolf effect in which occupants learn to disregard the channel altogether~\cite{Breznitz2013}.
\textit{Pull} explanations sidestep this estimation problem entirely. A request is itself evidence that the occupant both values the information and is currently available to process it.
Accordingly, we question whether \textit{push} explanations should be the default to explain automated driving behavior and hypothesize that \textit{pull} explanations are the better choice for increasing trust and system understanding in SAE Level 5 automated driving. 
Whereas explanation-timing studies ask \textit{when} the system should deliver an explanation, we ask \textit{who} should initiate it: the vehicle (\textit{push}) or the occupant (\textit{pull}).
Interruption costs and the risk of a cry-wolf effect motivate our comparison of \textit{push} and \textit{pull} explanations (RQ2). Since explanation needs and interruptibility may differ between users, we also consider individual characteristics as potential moderators (RQ3). We address these issues through the following research questions, beginning with RQ1, which serves to validate our experimental paradigm. Only if explanations significantly affect trust, potential differences in delivery modes (RQ2) can be meaningfully interpreted:

\begin{itemize}
    \item \textbf{RQ1:} Do the established trust benefits of natural-language explanations generalize to fully automated driving in a mixed-reality simulator? 
    \item \textbf{RQ2:} Are \textit{pull} or \textit{push} explanations preferable in terms of trust, system understanding, and mental workload?
    \item \textbf{RQ3:} Do individual differences (age, personality traits, driving experience, need for cognition, technology readiness) moderate preferences for explanation communication?
    \item \textbf{RQ4:} Does trust increase with repeated exposure to the automated driving system?
\end{itemize}

To answer these research questions and compare the effects of \textit{push} and \textit{pull} explanations on trust, system understanding, and mental workload, we conduct a preregistered\footnote{Preregistration: \url{https://doi.org/10.17605/OSF.IO/W4DAS}} within-subject mixed-reality simulator study (N = 29).

Our results confirm that explanations overall increase trust and system understanding compared to a no-explanation baseline. However, further analysis shows that only \textit{pull} explanations significantly increase trust over the baseline. Once individual differences are accounted for, trust is significantly higher with \textit{pull} than with \textit{push} explanations, with openness moderating this benefit. 
Furthermore, neither strategy increases mental workload, subjectively or in pupillometric measures. Our post hoc analysis also shows that participants selectively use the control that \textit{pull} explanations afford. Passengers requested explanations at 62\% of available opportunities. What drove requests was whether the cause of the behavior was perceptible, not its safety relevance.
Together, these findings suggest that \textit{pull} explanations are not only the preferable delivery mode but also the simpler one to realize, as they require no prediction of interruptibility or explanation need. This has direct practical relevance: while automated vehicles are already operating on public roads, reliable models of occupant interruptibility or users' explanation need remain out of reach. \textit{Pull} explanations can be a practical solution, as they require only an input modality that production vehicles already provide, and can therefore be deployed with current technology to make automated driving more transparent for a broad range of users.

In summary, this paper makes the following contributions:
\begin{itemize}
    \item We report an openly available and preregistered, within-subject mixed-reality simulator study ($N=29$) that compares \textit{push} and \textit{pull} explanation delivery, showing that \textit{pull} explanations increase trust over both the baseline and \textit{push} explanations, without a loss in system understanding or added mental workload.
    \item We provide an exploratory analysis of pull explanation requests, showing that requests are driven more by the perceptibility of the vehicle's behavior than by the situational safety relevance of an event.
    \item We discuss the practical implications of our findings, arguing that \textit{pull} explanations can be deployed with input modalities already available in production vehicles, without requiring interruptibility or explanation-need models that remain unresolved.
\end{itemize}

\section{Related Work}

Trust is central to the successful adoption of automated driving systems, and explanations are a promising means of supporting trust formation~\cite{wintersberger_explainable_2020}. The following section reviews research on trust in automation, the role of explanations in trust formation, and approaches to explaining vehicle behavior. 

\subsection{Trust in Automated Driving}

Trust in automation, commonly defined as the willingness to rely on an automated system under conditions of uncertainty and vulnerability~\cite{lee_trust_2004}, is a key factor for the successful adoption of fully automated vehicles~\cite{molnar_understanding_2018,zhang_trust_2023}.
Rather than representing a static attitude, trust develops continuously throughout the interaction with an automated vehicle as users repeatedly observe, interpret, and evaluate its behavior~\cite{hoff_trust_2015}.

Accordingly, trust formation can be seen as a multifactorial concept.~\citet{hoff_trust_2015} distinguish between dispositional, situational, and learned trust, emphasizing that trust emerges from the interaction between relatively stable user characteristics, the current interaction context, and accumulated experience with the system. Users therefore differ not only in their initial trust toward automated vehicles but also in how trust evolves over time~\cite{manchon_how_2022, qu_understanding_2023}.

Particularly, the role of dispositional trust has received increasing attention in automated driving research. Several studies demonstrate that technology affinity predicts users' willingness to trust automated vehicles~\cite{kraus_whats_2021, hegner_automatic_2019}. Likewise, personality traits influence both initial trust and subsequent trust development. Openness has been associated with greater acceptance of automated driving~\cite{aasvik_exploring_2025, qu_effects_2021}, yet contrasting findings indicate that higher openness is linked to lower trust in automated driving systems~\cite{li_personality_2020}. Neuroticism, anxiety-related traits, and negative emotionality have been shown to affect trust and adoption intentions negatively~\cite{aasvik_exploring_2025,qu_effects_2021,zhu_trust_2025, chien_relation_2016}. In addition, users differ in their willingness to engage with technology cognitively. Need for cognition describes the tendency to enjoy and engage in effortful thinking~\cite{cacioppo_need_1982} and may therefore influence how users seek, process, and benefit from explanatory information.

Trust development is further shaped by situational factors such as the driving environment. Individuals' perceived risk and driving context affect users' information needs, with feedback demand increasing when situational trust decreases~\cite{wintersberger_explainable_2020}. 

The third dimension, learned trust, develops through repeated interaction with the automated vehicle. Characteristics of the human–machine interface, such as transparency, the timing of information, and its presentation, have been shown to influence how users interpret vehicle behavior and how trust evolves over time~\cite{wang_effects_2011,koo_why_2015,kim_what_2023}.

Explanations are one important mechanism for supporting this trust formation process. By making otherwise unclear vehicle behavior understandable, explanations can foster trust, acceptance, and appropriate trust formation~\cite{koo_why_2015,wintersberger_explainable_2020,du_look_2019,colley_effects_2022,zhang_critical_2024}, which is particularly important in fully automated vehicles where passengers must rely on the vehicle without supervising its actions~\cite{choi_investigating_2015,lu_can_2022}. However, the effectiveness of explanations depends on how they are designed and presented~\cite{ha_effects_2020}. Given that trust itself is shaped by individual characteristics and the interaction context, explanation strategies may likewise differ in their effectiveness across users and situations~\cite{hartwich_improving_2021}. This motivates our investigation into whether allowing passengers to request explanations yields greater trust benefits than proactively delivering them, and whether these effects depend on individual user characteristics.

\subsection{Explaining Approaches of Automated Vehicle Behavior}

The literature proposes various approaches to communicating the behavior of automated vehicles. Many interfaces communicate the vehicle's state~\cite{colley_effects_2021, wintersberger_explainable_2020} and convey its behavioral intent~\cite{colley_effects_2024, kim_designing_2024}. However, recent work indicates that explanations that clarify the reasoning behind actions are more effective than those that merely describe actions or the vehicle's state~\cite{zhu_human-centric_2025}. These approaches often follow a \textit{Why--How} structure where the \textit{Why} communicates the cause of the vehicle's behavior and the \textit{How} explains the resulting action~\cite{zhu_human-centric_2025}. Using such causal structuring for explanations can support predictability, understanding, and trust by helping users connect system behavior to its underlying reasons~\cite{atakishiyev_incorporating_2024, omeiza_why_2021, koo_why_2015, du_look_2019}.

Existing explanation interfaces employ a variety of communication modalities, including visual feedback such as trajectory visualizations~\cite{colley_effects_2024} or textual overlays~\cite{zhang_critical_2024}, auditory feedback via sounds~\cite{kim_how_2024} or auditory natural language explanations~\cite{du_look_2019,zhang_impact_2023}, as well as multimodal combinations of visual and auditory cues~\cite{luo_whats_2025}.

Beyond the communication modality, the presentation of explanations also influences users' perception. In highly automated driving, anthropomorphic interface elements have been shown to foster trust and improve the perceived quality of interaction~\cite{ban_-vehicle_2025}. Existing concepts combine verbal and non-verbal cues, including facial expressions~\cite{cheng_driving_2022,knutzen_talk_2019}, gestures~\cite{chakravarthikumaran_social_2024}, and human-like voices~\cite{waytz_mind_2014}, to create the impression of a communicative driving avatar.
Natural language complements these anthropomorphic interfaces by providing a familiar medium for communicating the vehicle's reasoning. Since explanations represent a form of knowledge transfer within a social interaction~\cite{miller_explanation_2019}, natural language is well-suited for communicating the goals, intentions, and reasoning of automated vehicles, supporting explanations that align with how users naturally interpret automated behavior~\cite{gyevnar_people_2025}.
However, a meta-analysis of~\citet{arabian_how_2026} suggests that trust benefits depend on the specific anthropomorphic cues used. They find no significant overall effect of anthropomorphism on trust. Human-like voices show a small positive effect, whereas visual anthropomorphic interfaces alone did not~\cite{arabian_how_2026}.

Besides explanation content and modality, the timing of explanations plays an important role~\cite{tekkesinoglu_advancing_2025}. Explanations can be delivered proactively, in anticipation of an event, or reactively, after an event, often provided by the vehicle or on demand by the user. Prior studies suggest that explanation timing influences trust and user experience~\cite{zhang_what_2021, zhu_human-centric_2025}, while the effectiveness of different timing strategies may further depend on the criticality of the driving situation~\cite{kim_what_2023}. 

While recent work has investigated how systems should time explanations, comparatively little attention has been paid to who should control their initiation. Recent work argues that explanations should adapt to the driving situation and interaction context rather than follow a static communication strategy~\cite{meng_research_2026}. However, such approaches typically assume that the system determines when an explanation is needed.

While \textit{push} explanations ensure that information is communicated consistently and immediately, they may also provide information users neither need nor desire, potentially leading to information overload~\cite{ekman_creating_2018}. Related research on automated driving warnings further demonstrates a ``cry wolf'' effect, whereby repeated notifications can reduce attention and vigilance to subsequent system communication~\cite{wang_modeling_2026}. Although primarily studied for warnings, similar concerns may arise when explanations are provided too frequently or too intrusively, particularly when vehicle behavior is already apparent to users~\cite{kaufman_effects_2024, koo_why_2015, kou_when_2026}.

\textit{Pull} explanations provide an alternative by allowing occupants to request information when they are uncertain or need clarification. Such user-controlled explanations have been shown to be perceived as more intuitive and natural than continuously providing information proactively~\cite{taylor_reliable_2023}. However, it remains unclear whether this control provides measurable benefits over \textit{pushing} explanations.

\section{Methods}

To compare \textit{push} and \textit{pull} explanations in fully automated driving, we conduct a within-subject mixed-reality simulator study with a multimodal explanation interface. Our analysis combines preregistered tests of explanation preferences and individual differences with exploratory analyses of interviews and patterns of explanation requests.

\subsection{User Study and Data Collection}

We preregister the study on the Open Science Framework (OSF)\footnote{Preregistration: \url{https://doi.org/10.17605/OSF.IO/W4DAS}} prior to data collection, documenting our hypotheses and analysis decisions in advance, thereby supporting the confirmatory use of directional hypotheses~\cite{hales_one-tailed_2024}. The study design and hypotheses remain consistent with the preregistration. Minor adaptations to the analysis and terminology are documented and justified in \autoref{preregistration_changes}. The study protocol was approved prior to data collection by the IRB of Leipzig University. All data, analysis scripts, study materials, and the IRB approval are publicly available on OSF\footnote{OSF Repository: \url{https://doi.org/10.17605/OSF.IO/S52MU}}.

\paragraph{\textbf{Participants}}
We determine a target sample size through an a priori power analysis in G*Power~\cite{faulGPower3Flexible2007} for a one-way repeated-measures ANOVA with three measurements. Assuming a medium effect ($f = 0.25$, $\alpha = 0.05$, power $= 0.85$), the analysis indicates a target sample of $N = 31$. To account for potential dropouts, we recruit 34 participants through opportunity sampling. Participants are eligible if they are at least 18 years old, have normal or corrected-to-normal vision, and sufficient English proficiency to understand the explanations. Participation takes approximately 45 minutes and is compensated with €15. After excluding four participants due to technical failures and one due to motion sickness, the final sample comprises $N = 29$ (14 male, 14 female, 1 diverse; $M_\mathrm{age} = 29.8$, $SD = 8.1$; see Appendix, \autoref{tab:descriptives_study_sample}).

\paragraph{\textbf{Apparatus}}

To create an immersive driving experience, the study is conducted in a mixed-reality driving simulator that combines a physical vehicle mock-up with a virtual environment developed in \texttt{Unity}~\cite{unity} and displayed via a \texttt{Varjo XR-3} headset. Participants experience SAE Level 5~\cite{international_sae_2021} fully automated driving as front-seat passengers and interact with a passenger-facing infotainment system on a 17-inch center-stack touchscreen. The simulator setup follows the mixed-reality approach described by~\citet{ebel_mrdrive_2026}. Further pictures of the setup are available on OSF.

The virtual driving environment is built using core components of the open-source driving simulator by~\citet{bazilinskyy2020coupled}. It includes an urban road network with two- and four-lane streets, intersections, street lighting, and pedestrian crossings. The environment spans approximately $800 \times 800~m$ and is extended with high-fidelity buildings, traffic participants, and traffic infrastructure. Level-of-detail techniques ensure a stable frame rate of at least 60 frames per second, while post-processing effects such as bloom, ambient occlusion, and color grading enhance visual realism.

\begin{figure}
    \centering
    \includegraphics[width=1\linewidth]{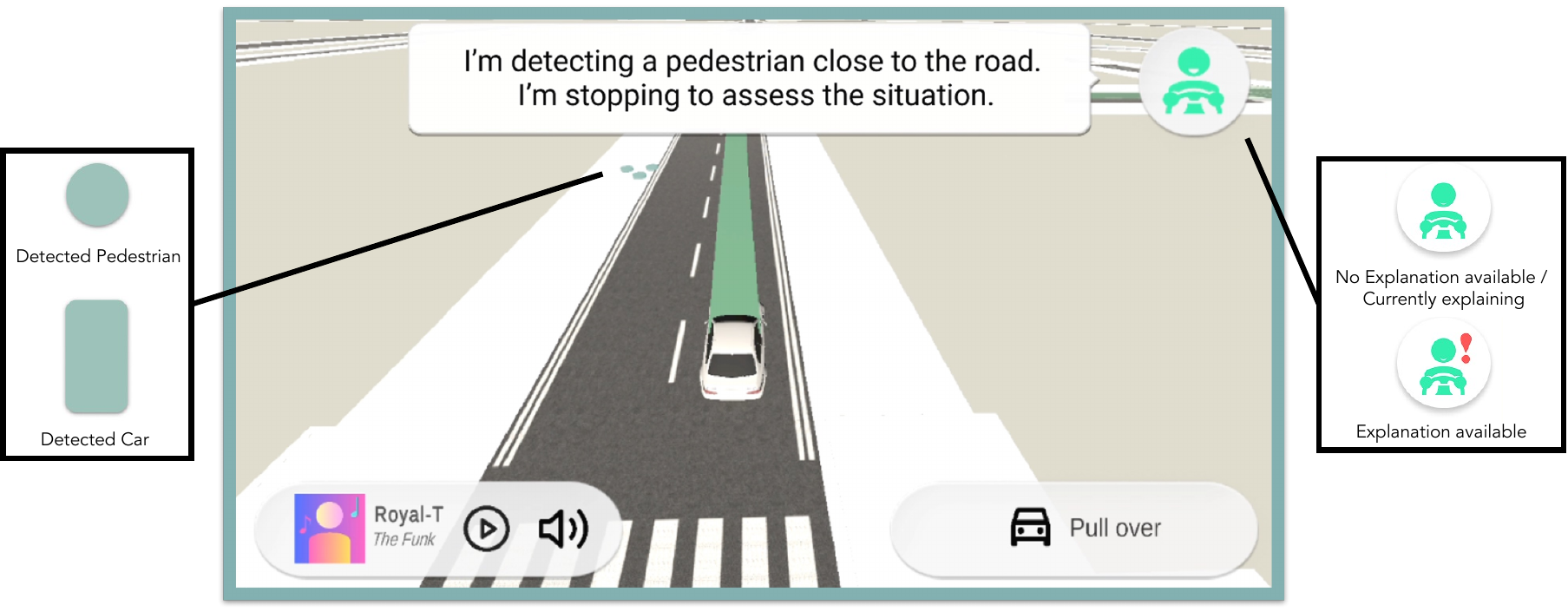}
    \caption{Interface design used in the simulator. The conversational agent provides explanations through a speech bubble and voice output. Visual markers indicate detected vehicles and pedestrians. In the \textit{pull} condition, a red exclamation mark next to the agent indicates that an explanation is available and can be requested by pressing the agent icon.}
    \Description{The display shows a white car and its planned path shaded in green. Teal circles represent detected pedestrians, and teal rounded rectangles represent detected cars. The speech bubble reads, ``I'm detecting a pedestrian close to the road. I'm stopping to assess the situation.'' The plain agent icon indicates that no explanation is available or that one is being delivered. Music controls and a Pull over button appear along the bottom.}
    \label{fig:interface_design}
\end{figure}

The user interface is designed in \texttt{Figma} and integrated into the mixed-reality environment using \texttt{Unity}. Inspired by Waymo One~\cite{waymoWaymoSelfDriving}, it displays a bird's-eye view of the traffic scene with markers for detected pedestrians and vehicles, complemented by a radio and dummy Pull-Over button for realism (see \autoref{fig:interface_design}). An anthropomorphic conversational agent delivers explanations via on-screen text and voice, following evidence supporting multimodal explanations in fully automated driving~\cite{zhu_human-centric_2025}. System sounds are created using \texttt{Audacity}~\cite{audacityteamAudacityFreeAudio2026}. Speech is generated with \texttt{ElevenLabs}~\cite{elevenlabs2026} using a prompt specifying an authoritative, gender-neutral voice with moderate pitch, soft tone, and deliberate pacing to convey competence while minimizing gender-related confounds~\citep{schmitt_role_2023}.

\begin{figure*}
    \centering
    \includegraphics[width=1\linewidth]{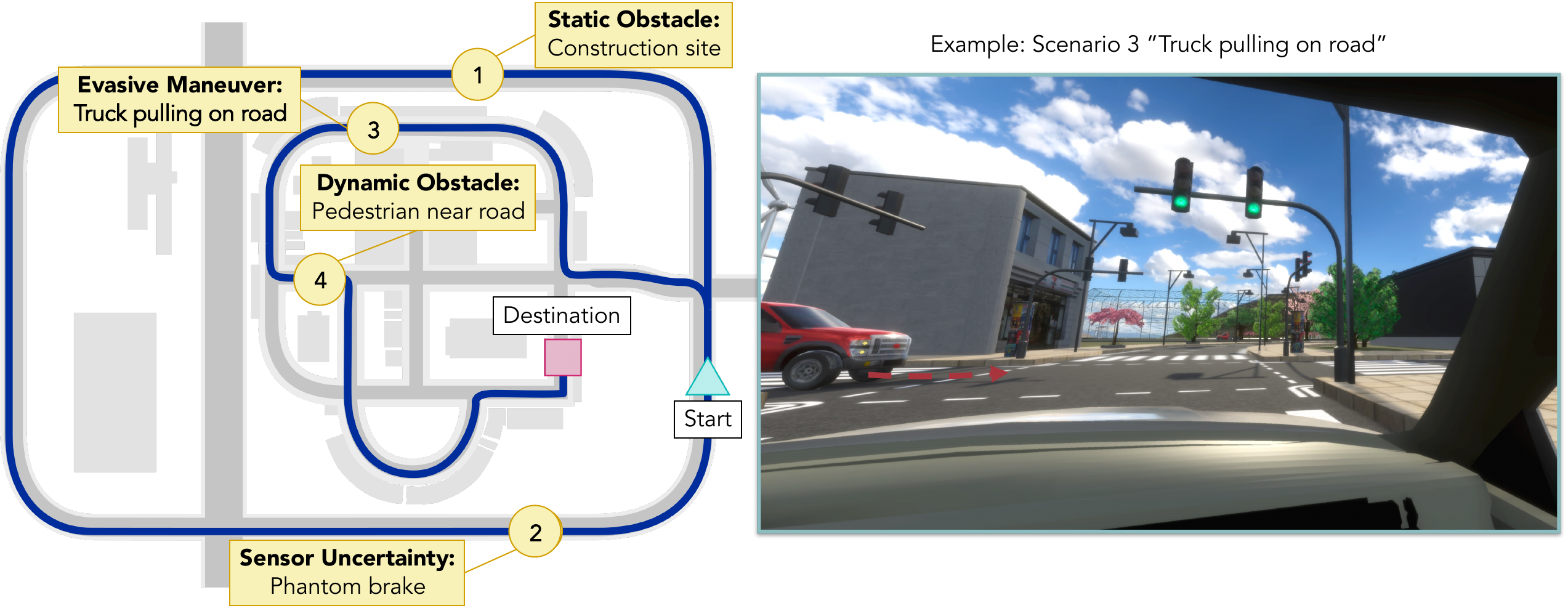}
    \caption{Example route through the simulated urban environment with four predefined critical events. Each route contains one static obstacle, one dynamic obstacle, one evasive maneuver, and one sensor uncertainty event, which are used as explanation triggers in the \textit{push} and \textit{pull} conditions.}
    \Description{Left: A blue route loops around the streets of a city map to the destination. Four numbered markers identify the events: 1, construction site; 2, phantom braking; 3, truck entering the road; and 4, pedestrian near the road. Right: A view through the windshield illustrates event 3. A red truck enters the intersection from the left, and a dashed arrow shows its path.}    \label{fig:route_example}
\end{figure*}

\paragraph{\textbf{Explanation Design}}

We compare three explanation strategies: In the baseline condition, the agent provides no explanations. In the \textit{push} condition, explanations are automatically delivered at predefined critical events. In the \textit{pull} condition, participants can request an explanation by pressing the agent icon when one becomes available. Availability is indicated by a notification sound and a red exclamation mark next to the icon.

Explanations are designed as concise natural-language utterances following a \textit{Why--How} structure, reflecting evidence that communicating causal relationships supports effective explanations~\cite{zhu_human-centric_2025}. The \textit{Why} communicates the situational cause of the vehicle's behavior (e.g., obstacle detection or sensor uncertainty), while the \textit{How} describes the resulting action (e.g., rerouting or stopping). Short sentences and explicit causal connectives facilitate interpretation~\cite{miller_explanation_2019}. Explanations use first-person phrasing (e.g., \textit{I am slowing down because...}) to present the vehicle as a communicative agent~\cite{ha_effects_2020}. Explanation content remains identical across push and pull conditions, isolating the effect of user control.

\paragraph{\textbf{Study Procedure}} 
Before the experiment, participants complete a pre-study questionnaire assessing demographics, driving experience, technology readiness, personality traits, and need for cognition, followed by a 50-second tutorial drive to familiarize themselves with the MR environment.

Participants then complete three separate five-minute drives in a within-subject repeated-measures design, experiencing one explanation condition in each drive. Route and condition order are counterbalanced using a Latin square design. Each route follows a distinct path through the simulated urban environment and contains four predefined critical events. Following typical event classes identified by~\citet{tan_driver_2025}, each route includes one static obstacle, one dynamic obstacle, one evasive maneuver, and one sensor uncertainty event. While these four event classes are represented in each route, the specific scenarios are unique to avoid repeating individual events across drives and minimize memory effects. \autoref{fig:route_example} illustrates one route as an example (descriptions of all events for every route are available on OSF).

After each of the three drives, participants complete questionnaires assessing situational trust, system understanding, and subjective mental workload. Following the three drives, participants take part in a semi-structured interview to provide qualitative feedback on the explanation interfaces and overall driving experience. All questionnaire and interview responses are available on OSF.

\subsection{Measures and Analysis}
\label{measures_and_analysis}

The primary dependent variables are situational trust, system understanding, and mental workload. To examine individual differences, we include personality traits, technology readiness, and need for cognition as dispositional moderators. We use established and validated measures where available and assess internal consistency using Cronbach's $\alpha$, confirming acceptable reliability for all multi-item scales.

\paragraph{\textbf{Dependent Variables}}

Situational trust is assessed after each drive using the adapted version of the Situational Trust Scale for Automated Driving (STS-AD) proposed by~\citet{holthausen_situational_2020}.

System understanding is assessed after each drive using an event-specific questionnaire following established item-construction guidelines~\cite{haladyna_developing_2013}. For each critical event, participants are shown a still image and rate four statements on a seven-point Likert scale: one reflecting the vehicle's specific reasoning, one correct but less specific reasoning, and two plausible distractors. This combines freeze-probe assessment with Likert-based evaluation, following approaches used in prior automated driving research~\cite{avetisyan_investigating_2022, forster_learning_2019, beggiato_learning_2015}. Rather than reducing understanding to a binary outcome, we derive a continuous score that distinguishes between specific and more general understanding. For each event, responses are aggregated as

\begin{equation}
U_e = \frac{C + wG + R(D_1) + R(D_2)}{1 + w + n_D},
\end{equation}

where $C$ and $G$ denote the specific and general correct explanations, $D_1$ and $D_2$ the distractors, $R(\cdot)$ reverse scoring, and $w=0.5$ weights the less specific explanation. Scores are averaged across all four events of a drive, with higher values indicating better understanding. The resulting scale shows acceptable internal consistency ($\alpha=0.71$).

Moreover, we assess mental workload with the mental demand, effort, and frustration subscales of the NASA-TLX introduced by~\citet{hart_development_1988}. We use only these subscales because they are most relevant to our questions and help keep the repeated post-scenario ratings brief.

In addition, we use pupil dilation as an objective assessment of mental workload~\cite{marquart_review_2015}. Pupil dilation is analyzed at two levels: (1) the block level, reflecting average mental workload across an entire drive, and (2) the event level, where pupil dilation is averaged over each of the four critical events and baseline-corrected by subtracting the mean residual from the five-second interval immediately preceding each event. To mitigate pupil dilation effects from ambient luminance, we correct raw signals using the \texttt{dpsm} toolkit~\citep{cai_opendpsm_2023}.

\paragraph{\textbf{Independent Variables}}
To explore individual differences in the effectiveness of explanation strategies and control for dispositional factors, participants complete a questionnaire on demographics, driving and automation experience, and three established psychometric instruments. It includes the validated four-item short form of the Need for Cognition Scale (NCS)~\cite{cacioppo_need_1982}, assessing the tendency to engage in and enjoy effortful cognitive activity, the Technology Readiness Index 2.0 (TRI 2.0), measuring the general predisposition to adopt and use new technologies~\cite{parasuraman_updated_2015}, and the Big Five Inventory–10 (BFI-10), a validated 10-item measure of the personality dimensions openness, conscientiousness, extraversion, agreeableness, and negative emotionality~\cite{rammstedt_measuring_2007}. The questionnaire and all scales of dependent and independent variables, including responses and eye-tracking data, are available on OSF.

\paragraph{\textbf{Data Analysis}}
Statistical analyses are conducted in \texttt{Python} using \texttt{SciPy}, \texttt{scikit-learn}, and \texttt{statsmodels}, with $\alpha=0.05$, and effect sizes and confidence intervals are reported where appropriate. As noted in the preregistration, we use repeated-measures ANOVAs to compare explanation conditions for situational trust, system understanding, and pupillometry. Subjective mental workload is analyzed using the Friedman test because the assumption of normality is violated. Significant omnibus effects are followed by pairwise tests with Holm correction. Spearman correlations are adjusted using the Benjamini--Hochberg procedure to control the false discovery rate.

To account for individual differences and examine moderation effects, we fit linear mixed-effects models in \texttt{R} using \texttt{lme4}~\cite{lme4} and \texttt{emmeans}~\cite{emmeans}, with participant-specific random intercepts. Starting with all candidate fixed effects, we perform backward model selection using likelihood-ratio tests and AIC/BIC. Moderation effects are examined by separately adding interactions between explanation condition and each dispositional metric, following the identical selection procedure.

Post-study interviews are analyzed using inductive thematic analysis~\cite{braun_using_2006}. Responses not given in English are translated and coded without predefined categories. Emerging themes are grouped into higher-level categories and iteratively discussed among the researchers until consensus is reached.

All analysis code is available on OSF.

\section{Results}

\begin{figure*}
    \centering

    \begin{minipage}[b]{\columnwidth}
        \centering
        \includegraphics[width=\linewidth]{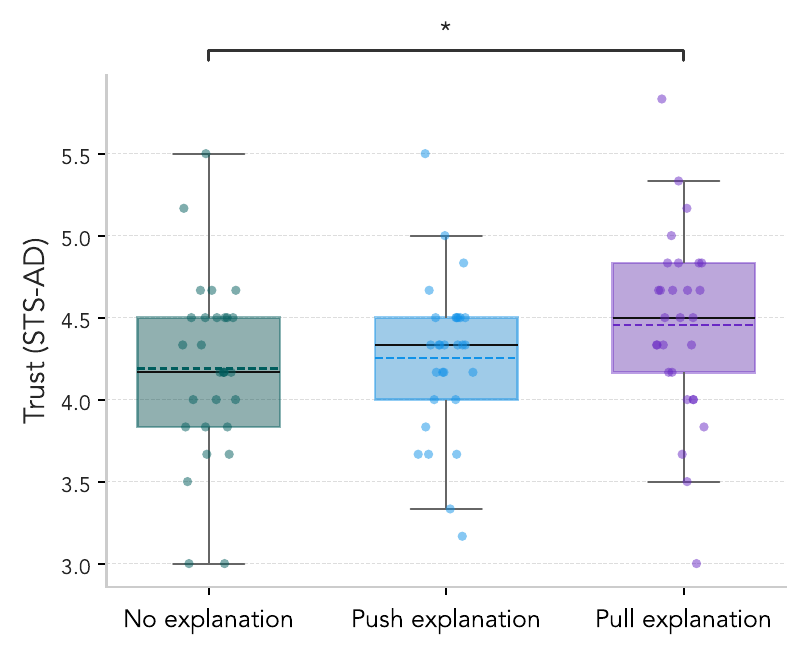}
        \caption*{a) Trust}
    \end{minipage}
    \hfill
    \begin{minipage}[b]{\columnwidth}
        \centering
        \includegraphics[width=\linewidth]{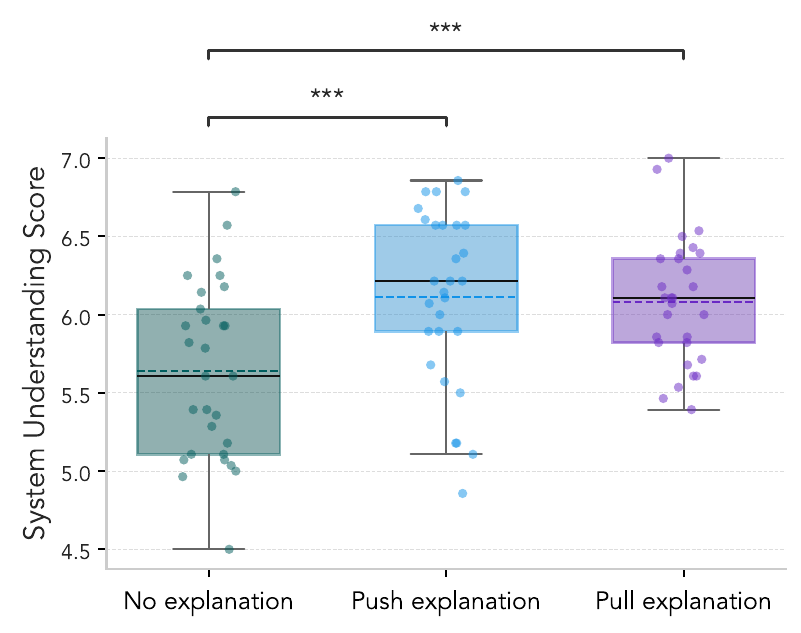}
        \caption*{b) System Understanding}
    \end{minipage}

    \caption{Distributions of outcome measures across the three explanation conditions. Brackets indicate significant pairwise differences after Holm correction.}
    \Description{Two boxplots show individual scores for no explanation, push, and pull. In the left panel, median trust (STS-AD) is approximately 4.2, 4.3, and 4.5, respectively. A significance bracket connects pull and no explanation. In the right panel, median system understanding is approximately 5.6, 6.2, and 6.1, respectively. Significance brackets connect both push and pull to the no-explanation condition.}
    \label{fig:boxplots}
\end{figure*}

We report the results in line with our preregistered research questions, followed by qualitative findings and an exploratory analysis of patterns of explanation requests.

\subsection{RQ1 \& RQ2: Do Pull Explanations Improve Trust, Understanding, and Mental Workload?}

The confirmatory analyses reveal differences between explanation strategies in situational trust and system understanding. Explaining the vehicle's behavior significantly affects situational trust (STS-AD: $F(2) = 3.61$, $p = 0.034$, $\eta^2_G = 0.044$) but also system understanding ($F(2) = 11.21$, $p < 0.001$, $\eta^2_G = 0.15$).

In line with directional hypothesis H1, we can verify that our explanation interface reproduces the established trust benefits of explanations over no-explanation conditions. Participants report significantly higher trust ($t(28) = 1.86$, $p = 0.037$, $d_z=0.35$ \ $[0.027, 0.66]$) in drives where explanations were available. Likewise, system understanding increases when explanations are provided ($t(28) = 4.15$, $p < 0.001$, $d_z=0.77 \ [0.42, 1.11]$).

To investigate H2 ("\textit{pull} explanations are preferable over \textit{push} explanations in terms of trust, system understanding and mental workload"), we conduct post hoc comparisons between the three explanation conditions. The analysis reveals that only \textit{pull} explanations significantly increase trust values towards the baseline condition ($t = 2.614, p_{\mathrm{Holm}} = 0.021$, $d_z = 0.49 \ [0.096, 0.87]$) (see \autoref{fig:boxplots}a). Trust does not differ significantly between \textit{pull} and \textit{push} explanations after Holm correction ($t = 1.94$, $p_{\mathrm{Holm}} = 0.060$, $d_z = 0.36 \ [-0.019, 0.73]$).

In contrast to trust, both explanation strategies improve system understanding (see \autoref{fig:boxplots}b). System understanding is significantly higher in both the \textit{pull} ($t = 3.75$, $p_{\mathrm{Holm}} < 0.001$, $d_z = 0.70 \ [0.29, 1.098]$) and the \textit{push} condition ($t = 3.89$, $p_{\mathrm{Holm}} < 0.001$, $d_z = 0.72 \ [0.31, 1.13]$) compared to giving no explanations. At the same time, no significant difference emerges between the two explanation strategies ($t = -0.36$, $p_{\mathrm{Holm}} = 0.64$), indicating that both formats improve users' understanding to a comparable extent.

To investigate whether \textit{push} and \textit{pull} explanations differ in mental workload, we analyze both subjective and objective measures. Subjective workload, measured using the NASA-TLX, does not differ significantly across conditions ($\chi^2(2) = 1.13$, $p = 0.57$). This pattern is also reflected in the objective workload measure based on luminance-corrected pupil dilation, which shows no significant differences across conditions ($N = 26$; three participants excluded due to erroneous eye-tracking signals). Neither the block-level analysis ($F(2) = 1.64$, $p = 0.21$) nor the event-level analysis ($F(2) = 1.38$, $p = 0.26$) described in \autoref{measures_and_analysis} reveals significant differences across conditions. Taken together, the subjective and objective measures show no evidence of increased mental workload with either \textit{push} or \textit{pull} explanations compared to driving without explanations. Likewise, we find no evidence that allowing users to request explanations themselves reduces workload relative to \textit{push} explanations.

To assess whether the findings remain robust when route and presentation order are taken into account, we supplement the preregistered analyses investigating H2 with linear mixed-effects models for trust, system understanding, and subjective mental workload (see Appendix, \autoref{tab:lmm_pairwise_contrasts}). Each model includes the explanation condition, route, and presentation order as fixed effects, along with a participant-specific random intercept. The supplementary models yielded the same pattern of statistically significant contrasts as the preregistered analyses, with one additional significant contrast. Trust was higher for
\textit{pull} than for \textit{push} explanations ($\beta = 0.21 [0.010,\ 0.41]$, $p_{\mathrm{Holm}} = 0.040$).

\subsection{\textbf{RQ3}: Do Individual Differences Moderate Explanation Preferences?}

Before examining the moderation effects of individual characteristics, we assess correlations among the included variables. No associations indicating potential multicollinearity emerge, except between driving frequency and driver's license status, for which only driving frequency is retained (see Appendix, \autoref{fig:correlation_heatmap}).

\begin{figure*}
    \centering

    \begin{minipage}[b]{\columnwidth}
        \centering
        \includegraphics[width=\linewidth]{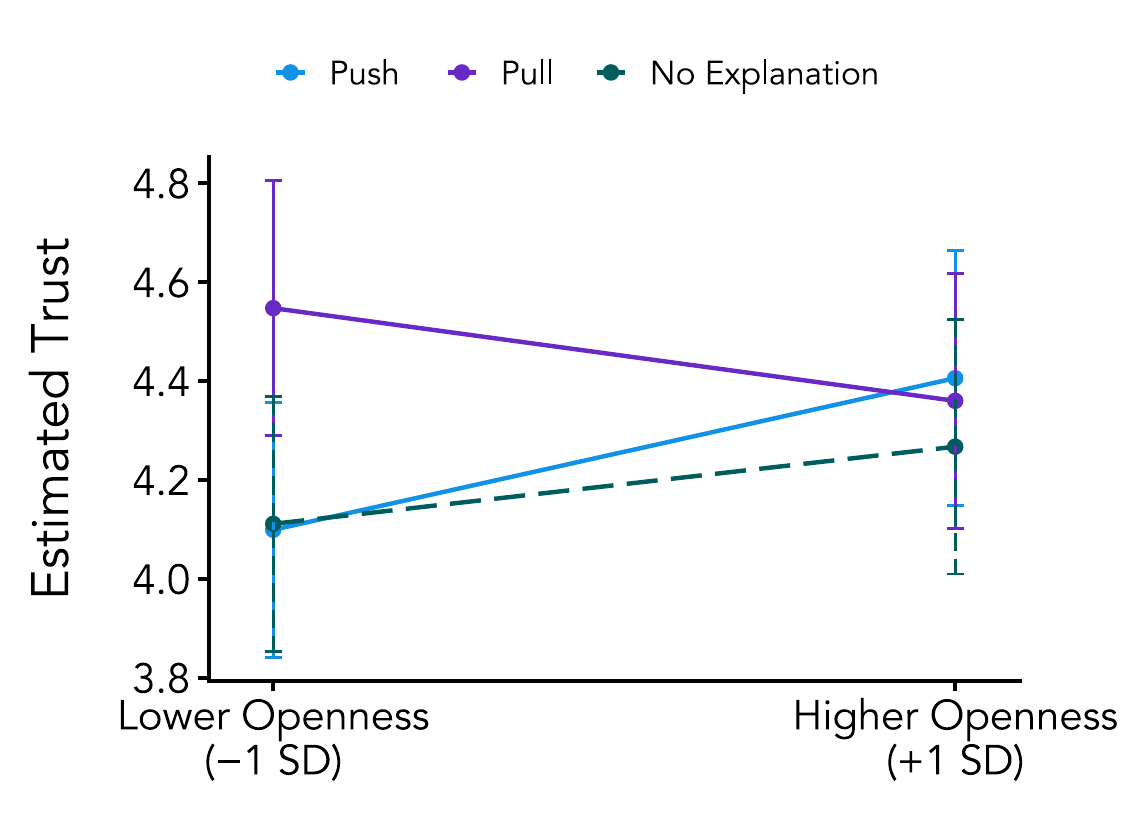}
        \caption*{(a) Trust $\times$ Openness}
    \end{minipage}
    \hfill
    \begin{minipage}[b]{\columnwidth}
        \centering
        \includegraphics[width=\linewidth]{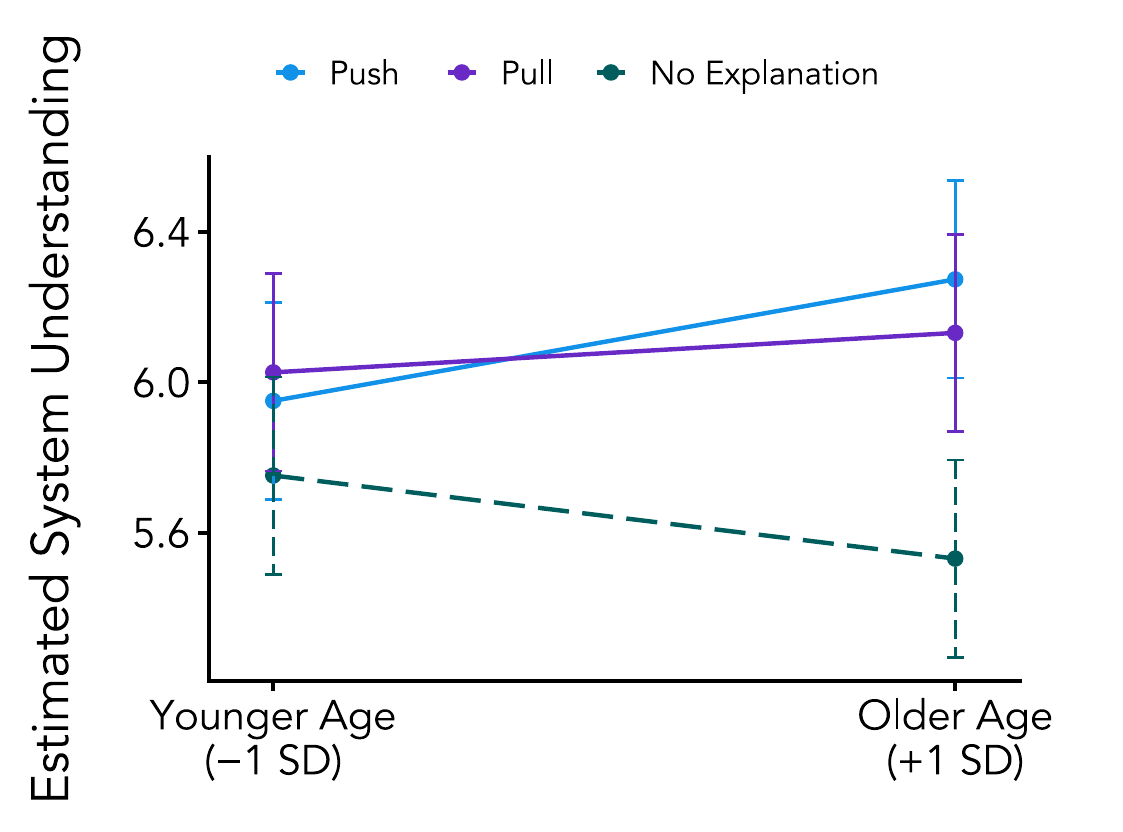}
        \caption*{(b) System Understanding $\times$ Age}
    \end{minipage}

    \caption{Interaction effects estimated from the linear mixed-effects models. Estimated marginal means (±95\% confidence intervals) are shown for each explanation condition at one standard deviation below and above the mean of the respective moderator.}
    \Description{In the left panel, estimated trust is highest for pull at lower openness. At higher openness, trust rises for push and no explanation and falls for pull, bringing the three estimates closer together. In the right panel, estimated system understanding rises from younger to older age most strongly for push and slightly for pull, while it falls for no explanation. Push has the highest estimate at older age.}
    \label{fig:interaction_effects}
\end{figure*}

\begin{table}
\centering
\caption{Linear mixed-effects model predicting trust. Model selection retained openness as the only moderator interacting with the condition. After backward elimination, the final model includes condition, openness, conscientiousness, technology readiness, and the condition × openness interaction.}
\label{tab:lmm_trust}
\small
\begin{tabular}{lrcrr}
\toprule
Predictor & $\beta$ & 95\% CI & $t$ & $p$ \\
\midrule
Intercept & $4.25^{***}$ & $[4.075,\ 4.43]$ & 47.81 & $<0.001$ \\

Push explanation & & & & \\
\quad Pull explanation & $0.20^{*}$ & $[0.0026,\ 0.40]$ & $2.031$ & $0.047$ \\
\quad No explanation & $-0.063$ & $[-0.26,\ 0.14]$ & $-0.64$ & $0.53$ \\

Openness & $0.15$ & $[-0.033,\ 0.34]$ & $1.65$ & $0.11$ \\
\enspace Pull $\times$ Open. & $-0.25^{*}$ & $[-0.45,\ -0.045]$ & $-2.45$ & $0.018$ \\
\enspace No expl. $\times$ Open. & $-0.075$ & $[-0.28,\ 0.13]$ & $-0.75$ & $0.46$ \\

Conscientiousness & $-0.23^{**}$ & $[-0.40,\ -0.060]$ & $-2.79$ & $0.010$ \\
Techn. Readiness & $0.29^{**}$ & $[0.11,\ 0.46]$ & $3.39$ & $0.0023$ \\

\midrule
Rand. intercept var. & $0.087$ & & & \\
Residual var.& $0.14$ & & & \\
\bottomrule
\end{tabular}

\footnotesize
$^{\boldsymbol{\cdot}}p<0.1$, $^{*}p<0.05$, $^{**}p<0.01$, $^{***}p<0.001$.
\end{table}

\subsubsection{Trust}

Once individual differences are accounted for, participants' trust is significantly higher for \textit{pull} compared to \textit{push} explanations ($\beta = 0.20$, $p = 0.047$). While the difference between \textit{pull} and \textit{push} is not significant in the corrected pairwise comparison, it is significant in the mixed-effects models and after controlling for individual differences (see \autoref{tab:lmm_trust}). Consistent with the pairwise comparisons, trust does not differ significantly between \textit{push} explanations and no explanations. Furthermore, the significant interaction effect between openness and the \textit{pull} explanation condition ($\beta = -0.247$, $p = 0.018$) reveals that higher openness is associated with a smaller trust benefit from pull explanations (see \autoref{fig:interaction_effects}a). Among the remaining dispositional factors, technology readiness is positively associated with general trust ($\beta = 0.289$, $p = 0.002$), whereas conscientiousness is negatively associated with trust ($\beta = -0.228$, $p = 0.010$). However, neither of these variables interacts with the explanation condition. All other dispositional factors show no significant effects on trust, nor do they improve model fit, and were excluded by backward selection as described in \autoref{measures_and_analysis}. The final model shows no loss of fit relative to the full model (likelihood-ratio test: $\chi^2(6)=5.47$, $p = 0.49$) and is preferable according to both AIC ($\Delta AIC = -6.53$) and BIC ($\Delta BIC = -21.33$).

\subsubsection{System Understanding}

While system understanding decreases substantially when users receive no explanations (\textit{push} vs. no explanation: $\beta = -0.47 \ [-0.68, -0.26]$, $p < 0.001$), the difference in understanding between \textit{push} and \textit{pull} explanations ($\beta = -0.034$, $p = 0.85$) remains not significant, after accounting for individual characteristics (see Appendix, \autoref{tab:lmm_understanding}).
Furthermore, moderator analyses identify age as the only individual characteristic interacting with the explanation condition. As shown in \autoref{fig:interaction_effects}b, older participants show a larger reduction in system understanding under the no-explanation condition ($\beta = -0.27 \ [-0.49, -0.054]$, $p = 0.015$). Among the dispositional measures, only driving frequency improves model fit. However, our model provides no evidence for a significant effect on system understanding ($\beta = 0.14$, $p = 0.057$). The remaining variables do not improve model fit and are therefore excluded from the final model.

\subsubsection{Mental Workload}

Consistent with the confirmatory analysis, we find no significant differences in mental workload across conditions after accounting for individual differences (\textit{push} vs.\ \textit{pull}: $\beta = 0.10$, $p = 0.85$; \textit{push} vs.\ no explanation: $\beta = -0.39$, $p = 0.48$). The model selection process retains openness as the only individual characteristic interacting with the explanation condition, while age and technology readiness remain as additional covariates. However, none of these effects significantly affect mental workload (see Appendix, \autoref{tab:lmm_workload}), indicating that neither the explanation strategy nor the measured dispositional and demographic characteristics show a reliable association with perceived mental workload.

\subsection{\textbf{RQ4:} Does Repeated Exposure Improve Trust and System Understanding?}

To address RQ4, we examine whether trust changes as participants gain experience with the automated driving system throughout the experiment. To this end, we first fit a reduced linear mixed-effects model that includes only the explanatory condition and the number of exposures (first, second, and third drive) as fixed effects. We then extend this model by adding the interaction between the number of exposures and the explanation condition to test whether the effects of the explanation strategies change with increasing experience.

We find no evidence that trust changes as participants gain experience with the automated driving system over the course of the experiment. Adding the number of completed drives (first, second, and third) to the condition-only model does not improve model fit ($\chi^2(2)=1.27$, $p=0.53$), indicating that the three consecutive five-minute drives do not yield systematic changes in trust. Likewise, including the interaction between accumulated driving experience and explanation condition does not improve model fit ($\chi^2(4)=4.86$, $p=0.30$), suggesting that the relative effects of the three explanation strategies remain unchanged throughout the experiment (see Appendix, \autoref{fig:trust_order}).

\subsection{Exploratory Analysis}

While the confirmatory analyses establish the effects of the explanation strategies, they do not explain how participants perceived the different explanation strategies and under which circumstances they requested explanations. We therefore complement the preregistered analysis with two exploratory investigations: an inductive thematic analysis of the post-study interviews and an analysis of patterns of explanation requests.

\begin{figure*}[h]
    \centering
    \includegraphics[width=1\linewidth]{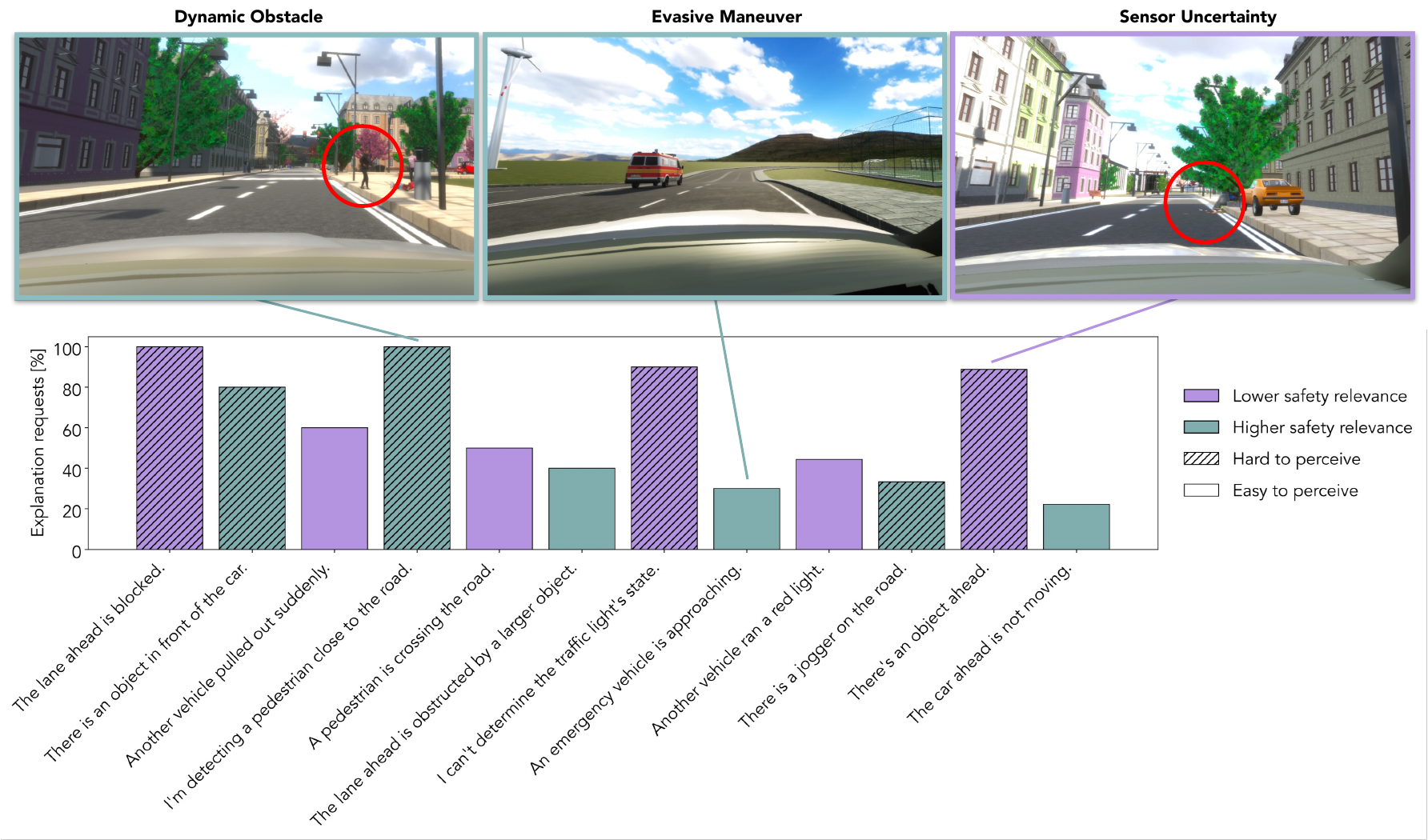}
    \caption{Percentage of participants requesting an explanation in the \textit{pull} condition for each explanation scenario, with selected scenarios illustrated by still images.}
    \Description{The bar chart compares the 12 event scenarios. Purple and teal bars indicate lower and higher safety relevance, respectively. Hatched bars mark hard-to-perceive events. Five of the six hard-to-perceive events prompted requests from at least 80\% of participants. Request rates were highest for a blocked lane and a pedestrian near the road (both 100\%) and lowest for a stopped car ahead (about 22\%). Three stills show a pedestrian near the curb (100\%), an approaching emergency vehicle (30\%), and an object ahead (about 89\%).}
    \label{fig:events_button_presses}
\end{figure*}

\subsubsection{Post-Study Interview Findings}

To complement the quantitative analysis with qualitative insights, we conduct an inductive thematic analysis of the post-study interviews as described in \autoref{measures_and_analysis}. Three central themes emerge across participants' responses.

\paragraph{\textbf{Explanations are valuable, particularly in ambiguous situations.}}
Most participants ($17/29$) describe the explanations as generally helpful for understanding the vehicle's behavior, while five participants note that they were mostly unnecessary as the vehicle's actions were already self-explanatory. Five participants link the value of explanations to ambiguous situations rather than considering them universally beneficial. For example, \texttt{P16} states that explanations were helpful ``in unclear situations'', whereas \texttt{P22} notes that ``most of the time the car's behavior was self-explanatory, but it was good to know, so that one didn't question the behavior any further.'' Likewise, ten participants explicitly wish they had received explanations during the baseline condition after unexpected stops or other confusing situations.

\paragraph{\textbf{Participants tend to favor control over explanation delivery.}}
Although participants are not explicitly asked to compare \textit{push} and \textit{pull} explanations, several comment on how explanations were delivered. While \texttt{P22} liked both ``\textit{pull} but also \textit{push}'' explanations, two participants explicitly preferred \textit{push} explanations as the most pleasant condition. Four participants state that they favored the \textit{pull} condition because it avoided unnecessary interruptions while still allowing explanations when desired. \texttt{P23} explains, ``constant explanations felt repetitive. I don't need to hear an explanation all the time. I prefer \textit{pull}.'' Similarly, \texttt{P25} notes that ``for long-time use \textit{push} explanations would be a bit annoying'' and suggests that ``explanations per click probably would be better.'' These responses indicate that explanation timing is not only a question of when explanations should be provided, but also who should control their delivery. 

\paragraph{\textbf{Explanations subjectively boost trust, but driving behavior and familiarity matter most.}}
Many participants ($17/29$) report that explanations increase their trust by making the vehicle's decisions easier to understand, although several describe their initial trust as already relatively high. \texttt{P6}, for example, states, ``yes, significantly. I knew what and why things happened,'' while \texttt{P32} notes, ``I trusted the system more even though I would have understood most of it anyways.'' At the same time, participants often attribute changes in trust more strongly to the vehicle's driving behavior and growing familiarity with the system. \texttt{P30} remarks that ``with each lap, I felt more confident,'' whereas \texttt{P16} distinguishes between explanations and vehicle behavior: ``in general explanations helped to increase trust, but the driver's behavior did not.'' This distinction is reflected in recurring criticism of the automated driving behavior itself. For instance, \texttt{P4} describes complete stops as ``not rational,'' while \texttt{P31} feels that the vehicle ``lacked anticipatory driving.''

\subsubsection{Patterns of Explanation Requests}

The post-study interviews suggest that participants selectively request explanations depending on whether they can relate to the driving behavior. As a follow-up, we examine how frequently explanations are requested and whether they follow systematic patterns across the different scenario types (static obstacles, dynamic obstacles, evasive maneuvers, and sensor uncertainty).

When given control over explanation delivery, participants request explanations in nearly two-thirds of available opportunities (72 of 116; 62.07\%). Notably, every explainable scenario elicits explanation requests from at least 30\% of the participants (see \autoref{fig:events_button_presses}).

To further explore in which scenarios explanations are \textit{pulled}, we conduct a post hoc classification of the twelve explanation events along two dimensions: \textit{potential safety relevance} and \textit{cause perceptibility}. To obtain sufficient observations per category for statistical analysis, the original event types are grouped into two conceptually related classes. Events involving \textit{dynamic obstacles} or \textit{evasive maneuvers} are classified as having \textit{high safety relevance}, whereas events involving \textit{static obstacles} or \textit{sensor uncertainty} are classified as having \textit{low safety relevance}. We further classify events by how easily the cause of the vehicle's behavior could be perceived. Causes are classified as \textit{easy to perceive} when they are clearly visible or accompanied by an auditory cue, and as \textit{hard to perceive} when they are peripheral and visually inconspicuous.

To investigate which of these factors predict explanation requests, we fit an exploratory generalized linear mixed-effects model with participant and incident event as random intercepts. Only cause perceptibility significantly predicts explanation requests. Events with low cause perceptibility are associated with eight times higher odds of requesting an explanation than events with highly perceptible causes ($OR = 10.30, 95\%~CI~[2.25, 46.80]$, $p = 0.0026$). In contrast, potential safety relevance does not significantly influence explanation requests ($OR = 1.33$, $95\%~CI~[0.35, 4.99]$, $p = 0.68$).

Notably, the three explanation opportunities requested by all participants correspond to situations in which the underlying cause is either difficult to perceive (e.g., ``a pedestrian is walking too close to the road'') or not observable at all due to sensor uncertainty (``the traffic light state cannot be determined because of adverse lighting conditions''). In contrast, the two least frequently requested explanations involve situations in which the cause is immediately apparent, either because it is centrally visible in the field of view (e.g., ``a vehicle running a red light'') or highlighted by an auditory cue (e.g., ``an emergency vehicle is approaching''), even though these situations are rather critical.

\section{Discussion}

Our results show that \textit{push} and \textit{pull} explanations both increase system understanding without increasing mental workload. However, only \textit{pull} explanations increase trust. Triangulating these quantitative results with our qualitative insights and exploratory analysis suggests that explanations are not universally beneficial but are most effective when users can request them based on their own informational needs. In the following, we discuss the practical implications of our work and how they inform the design of automated vehicles.

\subsection{Too Little or Too Much? Trust Formation is Sensitive to Explanation Frequency}

\textit{Pull} explanations were requested in 62\,\% of cases in which out-of-the-ordinary driving behavior occurred. While our results show that these \textit{pull} explanations improved trust compared to no explanations, the \textit{push} explanations that were provided in 100\,\% of cases did not. 
This indicates that while explanations can increase trust, their benefit diminishes when they are provided too frequently.

This finding aligns with related work that suggests that the relationship between AI transparency and trust is not linear but follows an inverted U-shaped pattern, with moderate transparency fostering trust more effectively than too little or too much~\cite{ngo_balancing_2025, kizilcec_how_2016}. Although this relationship has primarily been discussed in terms of the level of detail in explanations, our findings suggest that a similar trend may also apply to the frequency of explanation delivery in automated vehicles. 

Furthermore, the impact of explanations appears to depend on users' perception of the system's accuracy.~\citet{papenmeier_its_2022} show that for highly accurate AI systems, providing explanations can reduce trust. Our findings in automated driving are consistent with this observation. Participants report that they rarely requested explanations when the vehicle's behavior aligned with their expectations and how they would drive themselves. Providing explanations for already accurate and comprehensible behavior may therefore offer little additional value while increasing the risk of information overload, which can reduce the effectiveness of explanatory communication~\cite{tekkesinoglu_advancing_2025, ekman_creating_2018}.

\subsection{\textit{Pull} Works for Most with Limited Moderation by Individual Differences}

Contrary to our expectation that explanation preferences depend strongly on individual user characteristics, we find little evidence that the effectiveness of \textit{pull} explanations varies across users. Among the personality traits, only openness interacts significantly with the explanation condition: participants scoring higher in openness benefit less from \textit{pull} explanations in terms of trust. This can be linked to previous work showing that higher openness is associated with lower trust in automated driving~\cite{li_personality_2020}. Such participants may require more than explanatory information to increase their trust, suggesting that factors beyond transparency shape how they form trust.

Age is the only characteristic that significantly moderates system understanding. Older participants show a lower level of understanding when no explanations are provided. This difference disappears in both the \textit{push} and \textit{pull} conditions. Explanations may therefore compensate for age-related differences in understanding vehicle behavior, independent of how they are initiated. This is relevant because older adults are expected to benefit substantially from automated driving, which may help preserve personal mobility while reducing risks associated with age-related driving impairments~\cite{harper_estimating_2016}.

Independent of explanation effects, we replicate the positive association between technology readiness and trust in automation~\cite{kraus_whats_2021}. We also identify conscientiousness as a predictor of trust, although the direction differs from earlier reports~\cite{chien_relation_2016, ferronato_examination_2020}. 

While individual characteristics thus influence general trust in automated driving, they play only a limited role in determining who benefits from \textit{pull} explanations. This robustness is encouraging from a design perspective, as \textit{pull} interfaces appear to support a broad range of passengers without compromising trust or understanding for any subgroup.

\subsection{Repeated Exposure Does Not Affect Explanation Effects}

Neither trust nor system understanding increases significantly across the three experimental blocks. Although trust in automation can evolve through repeated interactions and accumulated experience~\cite{hoff_trust_2015}, three brief five-minute drives may provide insufficient exposure for such changes to emerge. Prior work suggests that trust depends not only on the amount of exposure but also on the diversity and informativeness of users' experiences~\cite{walker_trust_2023}. The limited duration and range of situations in our study may therefore explain why we observe no systematic change in trust or system understanding across drives.

At the same time, the effects of the explanation strategies do not depend on when they are experienced during the experiment. This suggests that the benefit of \textit{pull} explanations may remain stable with repeated exposure. However, the short, non-longitudinal nature of our study does not allow us to determine whether this stability persists over time.

\subsection{Good News for Interface Design: \textit{Pull} Explanations Make the Design of Automated Vehicles Easier}

Participants' interview responses indicate that always providing explanations, as in the \textit{push} condition, is almost never perceived as beneficial. 
Instead, \textit{push} explanations are sometimes described as unnecessary, repetitive, or excessive. This perception reflects the decision-theoretic principle that intelligent systems should communicate only when the expected benefit of an intervention outweighs its costs~\cite{horvitz2013attention}. Delivering explanations is thus a scheduling problem.
Our exploratory analysis shows that the quantity governing this schedule is not the safety relevance of an event, but rather whether the passenger perceives and understands the cause of the vehicle's behavior.
Rather than requesting explanations when a situation is inherently dangerous, participants appear to seek additional information when they cannot infer the vehicle's reasoning on their own.
To schedule \textit{push} explanations correctly, the vehicle would therefore need to infer each passenger's momentary informational needs, cognitive state, situation awareness, and system understanding. These factors are dynamic and partly unobservable, making inference inherently difficult.
\textit{Pull} explanations offer a practical solution. Instead of the system estimating whether additional information is needed, the decision is left to the user. This not only relieves the vehicle of an intractable inference problem, but may also guard against the cry-wolf effect~\cite{Breznitz2013}. Explanations that are requested rather than imposed cannot add to the stream of unwanted notifications that lead users to disregard the channel.
Advances in user modeling may eventually enable more targeted \textit{push} strategies~\cite{Ebel.Forces.2023, jokinen_predicting_2025}, but reliably predicting individual information needs will remain challenging, as perceptions of the same driving situation can vary substantially between users~\cite{lorenz_visual_2025}. Our findings suggest a simpler alternative: rather than predicting when passengers need explanations, let passengers decide for themselves.

\section{Limitations and Future Work}

Our findings should be interpreted in light of several limitations that also motivate directions for future work.
First, our findings concern explanations of vehicle behavior in fully automated driving (Levels 4/5) and cannot be generalized to lower automation levels requiring driver intervention. Safety-critical notifications should always remain system-initiated.
Second, despite high reported immersion, a simulator environment cannot fully reproduce naturalistic driving~\cite{Himmels02122025}, and participants reported differences from real-world driving that may have influenced trust.
Moreover, the brief five-minute exposure to each condition limits conclusions about long-term effects and captures only a limited range of driving situations. Future work should therefore investigate how explanation preferences and trust evolve over prolonged real-world use and across a broader range of everyday driving scenarios.
Although the AV-TLX~\cite{mosaferchi_av-tlx_2025} offers a domain-specific workload assessment, we used NASA-TLX~\cite{hart_development_1988} to reduce questionnaire length after each drive. Future studies should consider the AV-TLX to capture workload dimensions specific to automated driving better.
Furthermore, although participants were free to engage in other activities, they mostly observed the driving behavior. Follow-up studies should also consider users' momentary attention, as even in partially automated driving, passengers frequently engage in secondary tasks~\cite{Ebel.Regulation.2022, ebel_multitasking_2023}. Explanations may therefore compete with ongoing activities for attention, potentially increasing the disruptive effect of pushing explanations beyond what is observed in our study.
Further, it should be noted that accessibility of explanations was not evaluated in our study, and future work should consider alternatives to touchscreen requests, such as voice requests for passengers with motor impairments.
Finally, opportunity sampling resulted in a relatively homogeneous participant sample. As demographic and regional differences have been shown to influence interaction behavior~\cite{hilbert_drivers_2026, cooper_age-related_2020}, future studies should examine whether our findings generalize to more diverse populations and cultural contexts.

\section{Conclusion}

This paper investigates whether explanations in fully automated driving should be \textit{pushed} proactively by the vehicle or \textit{pulled} by passengers on demand. While we show that both explanation strategies improve passengers' understanding of the vehicle's behavior, neither seems to increase subjective or objective mental workload relative to baseline. Interestingly, only \textit{pull} explanations increase trust. Moreover, the trust benefits seem to generalize across most user groups and are complemented by qualitative findings showing that passengers prefer explanations when they actively need them rather than receiving them continuously. Beyond these empirical findings, our results offer a useful implication for automotive stakeholders: realizing in-vehicle explanation interfaces may be simpler than often assumed. Rather than predicting if and when passengers need an explanation, vehicles can identify potentially explanation-relevant situations, determine the reasoning behind their behavior, and let passengers decide whether to retrieve the explanation. This reduces the need to predict individual information needs and provides a comparatively simple path toward deploying explanations in real-world automated vehicles.

\section*{Ethics and Privacy Statement}

The study was reviewed and approved by the IRB of Leipzig University. All participants provided informed consent prior to participation and could withdraw from the study at any time without disadvantage. Participant data were collected and processed in accordance with applicable data protection requirements and analyzed in pseudonymized form. The study involved no risks beyond those typically associated with driving simulator studies, and participants were informed about potential simulator discomfort before participation.

\section*{Generative AI Usage Disclosure}

We used generative AI tools for language refinement (GPT 5.5 by OpenAI) and for generating the voice output for the explanations (ElevenLabs). All output was carefully reviewed and verified. We take full responsibility for the accuracy, originality, and integrity of the work.

\bibliographystyle{ACM-Reference-Format}
\bibliography{sample-base}

@String{Computing = "Computing" }

@String{Computer = "{IEEE} Computer" }

@String{Springer = "Springer-Verlag" }

@article{molnar_understanding_2018,
    title = {Understanding trust and acceptance of automated vehicles: {An} exploratory simulator study of transfer of control between automated and manual driving},
    volume = {58},
    issn = {1369-8478},
    shorttitle = {Understanding trust and acceptance of automated vehicles},
    url = {https://www.sciencedirect.com/science/article/pii/S1369847817306903},
    doi = {10.1016/j.trf.2018.06.004},
    urldate = {2026-07-10},
    journal = {Transportation Research Part F: Traffic Psychology and Behaviour},
    author = {Molnar, Lisa J. and Ryan, Lindsay H. and Pradhan, Anuj K. and Eby, David W. and St. Louis, Renée M. and Zakrajsek, Jennifer S.},
    month = oct,
    year = {2018},
    pages = {319--328},
}

@article{hoff_trust_2015,
    title = {Trust in {Automation}: {Integrating} {Empirical} {Evidence} on {Factors} {That} {Influence} {Trust}},
    volume = {57},
    issn = {0018-7208, 1547-8181},
    shorttitle = {Trust in {Automation}},
    doi = {10.1177/0018720814547570},
    number = {3},
    urldate = {2025-06-15},
    journal = {Human Factors: The Journal of the Human Factors and Ergonomics Society},
    author = {Hoff, Kevin Anthony and Bashir, Masooda},
    month = may,
    year = {2015},
    pages = {407--434},
}

@article{lee_trust_2004,
    title = {Trust in {Automation}: {Designing} for {Appropriate} {Reliance}},
    volume = {46},
    issn = {0018-7208},
    shorttitle = {Trust in {Automation}},
    doi = {10.1518/hfes.46.1.50_30392},
    number = {1},
    urldate = {2025-07-21},
    journal = {Human Factors: The Journal of the Human Factors and Ergonomics Society},
    author = {Lee, J. D. and See, K. A.},
    month = jan,
    year = {2004},
    pages = {50--80},
}

@incollection{zhang_trust_2023,
    address = {Cham},
    title = {Trust in {Automated} {Vehicle}: {A} {Meta}-{Analysis}},
    volume = {11},
    isbn = {978-3-031-10783-2 978-3-031-10784-9},
    shorttitle = {Trust in {Automated} {Vehicle}},
    doi = {10.1007/978-3-031-10784-9_13},
    urldate = {2025-06-15},
    booktitle = {Human-{Automation} {Interaction}},
    publisher = {Springer International Publishing},
    author = {Zhang, Zhengming and Tian, Renran and Duffy, Vincent G.},
    editor = {Duffy, Vincent G. and Landry, Steven J. and Lee, John D. and Stanton, Neville},
    year = {2023},
    pages = {221--234},
}

@article{parasuraman_updated_2015,
    title = {An {Updated} and {Streamlined} {Technology} {Readiness} {Index}: {TRI} 2.0},
    volume = {18},
    issn = {1094-6705, 1552-7379},
    shorttitle = {An {Updated} and {Streamlined} {Technology} {Readiness} {Index}},
    doi = {10.1177/1094670514539730},
    number = {1},
    urldate = {2026-04-28},
    journal = {Journal of Service Research},
    author = {Parasuraman, A. and Colby, Charles L.},
    month = feb,
    year = {2015},
    pages = {59--74},
}

@article{aasvik_exploring_2025,
    title = {Exploring the general acceptance factor for shared automated vehicles: the impact of personality traits and experimentally altered information},
    volume = {16},
    issn = {1664-1078},
    shorttitle = {Exploring the general acceptance factor for shared automated vehicles},
    url = {https://www.frontiersin.org/journals/psychology/articles/10.3389/fpsyg.2025.1531386/full},
    doi = {10.3389/fpsyg.2025.1531386},
    language = {English},
    urldate = {2026-07-10},
    journal = {Frontiers in Psychology},
    publisher = {Frontiers},
    author = {Aasvik, Ole and Ulleberg, Pål and Hagenzieker, Marjan},
    month = apr,
    year = {2025},
}

@article{qu_effects_2021,
    title = {The {Effects} of {Trait} {Anxiety} and the {Big} {Five} {Personality} {Traits} on {Self}-{Driving} {Car} {Acceptance}},
    volume = {48},
    issn = {0049-4488, 1572-9435},
    doi = {10.1007/s11116-020-10143-7},
    number = {5},
    urldate = {2026-04-28},
    journal = {Transportation},
    author = {Qu, Weina and Sun, Hongli and Ge, Yan},
    month = oct,
    year = {2021},
    pages = {2663--2679},
}

@article{zhu_trust_2025,
    title = {Trust in {Machines}: {How} {Personality} {Trait} {Shapes} {Static} and {Dynamic} {Trust} across {Different} {Human}–{Machine} {Interaction} {Modalities}},
    volume = {16},
    issn = {1664-1078},
    shorttitle = {Trust in {Machines}},
    doi = {10.3389/fpsyg.2025.1539054},
    urldate = {2026-04-15},
    journal = {Frontiers in Psychology},
    author = {Zhu, Yi and Hua, Guiqi and Liu, Xinning and Wang, Chang and Tang, Mingwei},
    month = apr,
    year = {2025},
    pages = {1539054},
}

@article{cacioppo_need_1982,
    title = {The {Need} for {Cognition}.},
    volume = {42},
    issn = {1939-1315, 0022-3514},
    doi = {10.1037/0022-3514.42.1.116},
    number = {1},
    urldate = {2025-08-05},
    journal = {Journal of Personality and Social Psychology},
    author = {Cacioppo, John T. and Petty, Richard E.},
    month = jan,
    year = {1982},
    pages = {116--131},
}

@inproceedings{wintersberger_explainable_2020,
    address = {Virtual Event DC USA},
    title = {Explainable {Automation}: {Personalized} and {Adaptive} {UIs} to {Foster} {Trust} and {Understanding} of {Driving} {Automation} {Systems}},
    isbn = {978-1-4503-8065-2},
    shorttitle = {Explainable {Automation}},
    doi = {10.1145/3409120.3410659},
    urldate = {2025-08-28},
    booktitle = {12th {International} {Conference} on {Automotive} {User} {Interfaces} and {Interactive} {Vehicular} {Applications}},
    publisher = {ACM},
    author = {Wintersberger, Philipp and Nicklas, Hannah and Martlbauer, Thomas and Hammer, Stephan and Riener, Andreas},
    month = sep,
    year = {2020},
    pages = {252--261},
}

@article{koo_why_2015,
    title = {Why {Did} {My} {Car} {Just} {Do} {That}? {Explaining} {Semi}-{Autonomous} {Driving} {Actions} to {Improve} {Driver} {Understanding}, {Trust}, and {Performance}},
    volume = {9},
    issn = {1955-2513, 1955-2505},
    shorttitle = {Why {Did} {My} {Car} {Just} {Do} {That}?},
    doi = {10.1007/s12008-014-0227-2},
    number = {4},
    urldate = {2025-06-15},
    journal = {International Journal on Interactive Design and Manufacturing (IJIDeM)},
    author = {Koo, Jeamin and Kwac, Jungsuk and Ju, Wendy and Steinert, Martin and Leifer, Larry and Nass, Clifford},
    month = nov,
    year = {2015},
    pages = {269--275},
}

@article{kim_what_2023,
    title = {What and {When} to {Explain}? {On}-road {Evaluation} of {Explanations} in {Highly} {Automated} {Vehicles}},
    volume = {7},
    shorttitle = {What and {When} to {Explain}?},
    url = {https://dl.acm.org/doi/10.1145/3610886},
    doi = {10.1145/3610886},
    number = {3},
    urldate = {2026-04-07},
    journal = {Proc. ACM Interact. Mob. Wearable Ubiquitous Technol.},
    author = {Kim, Gwangbin and Yeo, Dohyeon and Jo, Taewoo and Rus, Daniela and Kim, SeungJun},
    month = sep,
    year = {2023},
    pages = {104:1--104:26},
}

@article{wang_effects_2011,
    title = {The {Effects} of {Design} {Features} on {Users}' {Trust} in and {Reliance} on a {Combat} {Identification} {System}},
    volume = {55},
    issn = {1071-1813, 2169-5067},
    doi = {10.1177/1071181311551077},
    number = {1},
    urldate = {2026-06-08},
    journal = {Proceedings of the Human Factors and Ergonomics Society Annual Meeting},
    author = {Wang, Lu and Jamieson, Greg A. and Hollands, Justin G.},
    month = sep,
    year = {2011},
    pages = {375--379},
}

@article{du_look_2019,
    title = {Look {Who}'s {Talking} {Now}: {Implications} of {AV}'s {Explanations} on {Driver}'s {Trust}, {AV} {Preference}, {Anxiety} and {Mental} {Workload}},
    volume = {104},
    issn = {0968090X},
    shorttitle = {Look {Who}'s {Talking} {Now}},
    doi = {10.1016/j.trc.2019.05.025},
    urldate = {2026-06-23},
    journal = {Transportation Research Part C: Emerging Technologies},
    author = {Du, Na and Haspiel, Jacob and Zhang, Qiaoning and Tilbury, Dawn and Pradhan, Anuj K. and Yang, X. Jessie and Robert, Lionel P.},
    month = jul,
    year = {2019},
    pages = {428--442},
}

@article{colley_effects_2022,
    title = {Effects of {Scene} {Detection}, {Scene} {Prediction}, and {Maneuver} {Planning} {Visualizations} on {Trust}, {Situation} {Awareness}, and {Cognitive} {Load} in {Highly} {Automated} {Vehicles}},
    volume = {6},
    url = {https://dl.acm.org/doi/10.1145/3534609},
    doi = {10.1145/3534609},
    number = {2},
    urldate = {2026-07-14},
    journal = {Proceedings of the ACM on Interactive, Mobile, Wearable and Ubiquitous Technologies},
    author = {Colley, Mark and Rädler, Max and Glimmann, Jonas and Rukzio, Enrico},
    month = jul,
    year = {2022},
    pages = {49:1--49:21},
}

@article{colley_effects_2024,
    title = {Effects of {Uncertain} {Trajectory} {Prediction} {Visualization} in {Highly} {Automated} {Vehicles} on {Trust}, {Situation} {Awareness}, and {Cognitive} {Load}},
    volume = {7},
    url = {https://dl.acm.org/doi/10.1145/3631408},
    doi = {10.1145/3631408},
    number = {4},
    urldate = {2026-04-08},
    journal = {Proc. ACM Interact. Mob. Wearable Ubiquitous Technol.},
    author = {Colley, Mark and Speidel, Oliver and Strohbeck, Jan and Rixen, Jan Ole and Belz, Jan Henry and Rukzio, Enrico},
    month = jan,
    year = {2024},
    pages = {153:1--153:23},
}

@inproceedings{colley_effects_2021,
    address = {New York, NY, USA},
    series = {{CHI} '21},
    title = {Effects of {Semantic} {Segmentation} {Visualization} on {Trust}, {Situation} {Awareness}, and {Cognitive} {Load} in {Highly} {Automated} {Vehicles}},
    isbn = {978-1-4503-8096-6},
    url = {https://dl.acm.org/doi/10.1145/3411764.3445351},
    doi = {10.1145/3411764.3445351},
    urldate = {2026-07-14},
    booktitle = {Proceedings of the 2021 {CHI} {Conference} on {Human} {Factors} in {Computing} {Systems}},
    publisher = {Association for Computing Machinery},
    author = {Colley, Mark and Eder, Benjamin and Rixen, Jan Ole and Rukzio, Enrico},
    year = {2021},
    pages = {1--11},
}

@article{kim_designing_2024,
    title = {Designing user interfaces for partially automated {Vehicles}: {Effects} of information and modality on trust and acceptance},
    volume = {103},
    issn = {1369-8478},
    shorttitle = {Designing user interfaces for partially automated {Vehicles}},
    url = {https://www.sciencedirect.com/science/article/pii/S1369847824000305},
    doi = {10.1016/j.trf.2024.02.009},
    urldate = {2026-07-14},
    journal = {Transportation Research Part F: Traffic Psychology and Behaviour},
    author = {Kim, Soyeon and He, Xiaolin and van Egmond, René and Happee, Riender},
    month = may,
    year = {2024},
    pages = {404--419},
}

@misc{atakishiyev_incorporating_2024,
    title = {Incorporating {Explanations} into {Human}-{Machine} {Interfaces} for {Trust} and {Situation} {Awareness} in {Autonomous} {Vehicles}},
    copyright = {Creative Commons Attribution 4.0 International},
    doi = {10.48550/ARXIV.2404.07383},
    urldate = {2025-06-15},
    publisher = {arXiv},
    author = {Atakishiyev, Shahin and Salameh, Mohammad and Goebel, Randy},
    year = {2024},
}

@misc{ebel_mrdrive_2026,
    title = {{MRDrive}: {An} {Open} {Source} {Mixed} {Reality} {Driving} {Simulator} for {Automotive} {User} {Research}},
    copyright = {Creative Commons Attribution 4.0 International},
    shorttitle = {{MRDrive}},
    doi = {10.48550/ARXIV.2603.08080},
    urldate = {2026-07-06},
    publisher = {arXiv},
    author = {Ebel, Patrick and Miazga, Michał Patryk and Lorenz, Martin and Getselev, Timur and Bazilinskyy, Pavlo and Conzen, Celine},
    year = {2026},
}

@misc{international_sae_2021,
    title = {{SAE} {J3016}: {Taxonomy} and {Definitions} for {Terms} {Related} to {Driving} {Automation} {Systems} for {On}-{Road} {Motor} {Vehicles}},
    author = {International, S. A. E.},
    year = {2021},
}

@misc{waymoWaymoSelfDriving,
	author = {Waymo},
	title = {{W}aymo - {S}elf-{D}riving {C}ars - {A}utonomous {V}ehicles - {R}ide-{H}ail --- waymo.com},
	howpublished = {\url{https://waymo.com/}},
	year = {},
	note = {[Accessed 14-07-2026]},
}

@article{zhu_human-centric_2025,
    title = {Human-{Centric} explanations for users in automated {Vehicles}: {A} systematic review},
    volume = {220},
    issn = {0001-4575},
    shorttitle = {Human-{Centric} explanations for users in automated {Vehicles}},
    url = {https://www.sciencedirect.com/science/article/pii/S0001457525002386},
    doi = {10.1016/j.aap.2025.108152},
    urldate = {2026-04-09},
    journal = {Accident Analysis \& Prevention},
    author = {Zhu, Zishuo and Li, Xiaomeng and Delhomme, Patricia and Schroeter, Ronald and Glaser, Sebastien and Rakotonirainy, Andry},
    month = sep,
    year = {2025},
    pages = {108152},
}

@article{zhang_critical_2024,
    title = {Critical roles of explainability in shaping perception, trust, and acceptance of autonomous vehicles},
    volume = {100},
    issn = {0169-8141},
    url = {https://www.sciencedirect.com/science/article/pii/S0169814124000246},
    doi = {10.1016/j.ergon.2024.103568},
    urldate = {2026-04-07},
    journal = {International Journal of Industrial Ergonomics},
    author = {Zhang, Tingru and Li, Weitao and Huang, Weixing and Ma, Liang},
    month = mar,
    year = {2024},
    pages = {103568},
}

@inproceedings{omeiza_why_2021,
    address = {Tokoname, Japan},
    title = {Why {Not} {Explain}? {Effects} of {Explanations} on {Human} {Perceptions} of {Autonomous} {Driving}},
    shorttitle = {Why {Not} {Explain}?},
    url = {https://doi.org/10.1109/ARSO51874.2021.9542835},
    doi = {10.1109/ARSO51874.2021.9542835},
    urldate = {2026-07-15},
    booktitle = {2021 {IEEE} {International} {Conference} on {Advanced} {Robotics} and {Its} {Social} {Impacts} ({ARSO})},
    publisher = {IEEE Press},
    author = {Omeiza, Daniel and Kollnig, Konrad and Web, Helena and Jirotka, Marina and Kunze, Lars},
    month = jul,
    year = {2021},
    pages = {194--199},
}

@article{ha_effects_2020,
    title = {Effects of {Explanation} {Types} and {Perceived} {Risk} on {Trust} in {Autonomous} {Vehicles}},
    volume = {73},
    issn = {13698478},
    doi = {10.1016/j.trf.2020.06.021},
    urldate = {2026-06-08},
    journal = {Transportation Research Part F: Traffic Psychology and Behaviour},
    author = {Ha, Taehyun and Kim, Sangyeon and Seo, Donghak and Lee, Sangwon},
    month = aug,
    year = {2020},
    pages = {271--280},
}

@article{kou_when_2026,
	title = {When, {Who}, and {Why}: {Exploring} {Occupants}’ {Demand} of {Explanations} from {Autonomous} {Vehicles}},
	volume = {42},
	issn = {1044-7318},
	shorttitle = {When, {Who}, and {Why}},
	url = {https://doi.org/10.1080/10447318.2025.2544229},
	doi = {10.1080/10447318.2025.2544229},
	number = {7},
	urldate = {2026-04-09},
	journal = {International Journal of Human–Computer Interaction},
	publisher = {Taylor \& Francis},
	author = {Kou, Yilin and Zhou, Qian and Wang, Shuguang and Yu, Nancy Xiaonan and Lu, Zhicong and Wang, Jianping},
	month = apr,
	year = {2026},
	note = {\_eprint: https://doi.org/10.1080/10447318.2025.2544229},
	pages = {5331--5356},
}

@article{kim_how_2024,
    title = {How manoeuvre information via auditory (spatial and beep) and visual {UI} can enhance trust and acceptance in automated driving},
    volume = {100},
    issn = {1369-8478},
    url = {https://www.sciencedirect.com/science/article/pii/S1369847823002437},
    doi = {10.1016/j.trf.2023.11.007},
    urldate = {2026-04-08},
    journal = {Transportation Research Part F: Traffic Psychology and Behaviour},
    author = {Kim, Soyeon and van Egmond, René and Happee, Riender},
    month = jan,
    year = {2024},
    pages = {22--36},
}

@article{zhang_impact_2023,
	title = {The {Impact} of {Modality}, {Technology} {Suspicion}, and {NDRT} {Engagement} on the {Effectiveness} of {AV} {Explanations}},
	volume = {11},
	issn = {2169-3536},
	url = {https://ieeexplore.ieee.org/document/10209159},
	doi = {10.1109/ACCESS.2023.3302261},
	urldate = {2026-07-16},
	journal = {IEEE Access},
	author = {Zhang, Qiaoning and Esterwood, Connor and Pradhan, Anuj K. and Tilbury, Dawn and Yang, X. Jessie and Robert, Lionel P.},
	year = {2023},
	pages = {81981--81994},
}

@misc{luo_whats_2025,
    title = {"{What}'s {Happening}"- {A} {Human}-centered {Multimodal} {Interpreter} {Explaining} the {Actions} of {Autonomous} {Vehicles}},
    copyright = {arXiv.org perpetual, non-exclusive license},
    doi = {10.48550/ARXIV.2501.05322},
    urldate = {2025-06-15},
    publisher = {arXiv},
    author = {Luo, Xuewen and Ding, Fan and Chen, Ruiqi and Panda, Rishikesh and Loo, Junnyong and Zhang, Shuyun},
    year = {2025},
}

@article{waytz_mind_2014,
    title = {The {Mind} in the {Machine}: {Anthropomorphism} {Increases} {Trust} in an {Autonomous} {Vehicle}},
    volume = {52},
    issn = {00221031},
    shorttitle = {The {Mind} in the {Machine}},
    doi = {10.1016/j.jesp.2014.01.005},
    urldate = {2025-06-15},
    journal = {Journal of Experimental Social Psychology},
    author = {Waytz, Adam and Heafner, Joy and Epley, Nicholas},
    month = may,
    year = {2014},
    pages = {113--117},
}

@article{ban_-vehicle_2025,
    title = {In-{Vehicle} {Virtual} {Agents}: {A} {Systematic} {Review} of {Anthropomorphism} and {Its} {Impacts} {Paper} {Preparation}},
    volume = {69},
    issn = {1071-1813},
    shorttitle = {In-{Vehicle} {Virtual} {Agents}},
    url = {https://doi.org/10.1177/10711813251357934},
    doi = {10.1177/10711813251357934},
    language = {EN},
    number = {1},
    urldate = {2026-07-16},
    journal = {Proceedings of the Human Factors and Ergonomics Society Annual Meeting},
    publisher = {SAGE Publications Inc},
    author = {Ban, Gayoung and Jeon, Myounghoon},
    month = sep,
    year = {2025},
    pages = {962--967},
}

@inproceedings{chakravarthikumaran_social_2024,
    address = {Boulder CO USA},
    title = {A {Social} {Approach} for {Autonomous} {Vehicles}: {A} {Robotic} {Object} to {Enhance} {Passengers}' {Sense} of {Safety} and {Trust}},
    isbn = {979-8-4007-0322-5},
    shorttitle = {A {Social} {Approach} for {Autonomous} {Vehicles}},
    doi = {10.1145/3610977.3634998},
    urldate = {2025-06-15},
    booktitle = {Proceedings of the 2024 {ACM}/{IEEE} {International} {Conference} on {Human}-{Robot} {Interaction}},
    publisher = {ACM},
    author = {Chakravarthi Kumaran, Srivatsan and Bechor, Toam and Erel, Hadas},
    month = mar,
    year = {2024},
    pages = {86--95},
}

@article{cheng_driving_2022,
    title = {Driving {With} {Agents}: {Investigating} the {Influences} of {Anthropomorphism} {Level} and {Physicality} of {Agents} on {Drivers}' {Perceived} {Control}, {Trust}, and {Driving} {Performance}},
    volume = {13},
    issn = {1664-1078},
    shorttitle = {Driving {With} {Agents}},
    url = {https://www.frontiersin.org/journals/psychology/articles/10.3389/fpsyg.2022.883417/full},
    doi = {10.3389/fpsyg.2022.883417},
    language = {English},
    urldate = {2026-07-16},
    journal = {Frontiers in Psychology},
    publisher = {Frontiers},
    author = {Cheng, Peiyao and Meng, Fangang and Yao, Jie and Wang, Yiran},
    month = jun,
    year = {2022},
}

@inproceedings{knutzen_talk_2019,
    address = {New York, NY, USA},
    series = {{AutomotiveUI} '19},
    title = {Talk to me! exploring stereoscopic {3D} anthropomorphic virtual assistants in automated vehicles},
    isbn = {978-1-4503-6920-6},
    url = {https://dl.acm.org/doi/10.1145/3349263.3351503},
    doi = {10.1145/3349263.3351503},
    urldate = {2026-07-16},
    booktitle = {Proceedings of the 11th {International} {Conference} on {Automotive} {User} {Interfaces} and {Interactive} {Vehicular} {Applications}: {Adjunct} {Proceedings}},
    publisher = {Association for Computing Machinery},
    author = {Knutzen, Kathrin and Weidner, Florian and Broll, Wolfgang},
    month = sep,
    year = {2019},
    pages = {363--368},
}

@article{miller_explanation_2019,
    title = {Explanation in {Artificial} {Intelligence}: {Insights} from the {Social} {Sciences}},
    volume = {267},
    issn = {00043702},
    shorttitle = {Explanation in {Artificial} {Intelligence}},
    doi = {10.1016/j.artint.2018.07.007},
    urldate = {2025-06-15},
    journal = {Artificial Intelligence},
    author = {Miller, Tim},
    month = feb,
    year = {2019},
    pages = {1--38},
}

@article{meng_research_2026,
    title = {Research on dynamic design strategies for explanatory information in intelligent driving based on user cognitive state},
    volume = {120},
    issn = {1369-8478},
    url = {https://www.sciencedirect.com/science/article/pii/S1369847826001518},
    doi = {10.1016/j.trf.2026.103656},
    urldate = {2026-07-16},
    journal = {Transportation Research Part F: Traffic Psychology and Behaviour},
    author = {Meng, Li and Wang, Zixin and Zhou, Jia and Tang, Chaolan and Yang, Xian},
    month = may,
    year = {2026},
    pages = {103656},
}

@article{hartwich_improving_2021,
    title = {Improving {Passenger} {Experience} and {Trust} in {Automated} {Vehicles} {Through} {User}-{Adaptive} {HMIs}: “{The} {More} the {Better}” {Does} {Not} {Apply} to {Everyone}},
    volume = {3},
    issn = {2673-2726},
    shorttitle = {Improving {Passenger} {Experience} and {Trust} in {Automated} {Vehicles} {Through} {User}-{Adaptive} {HMIs}},
    doi = {10.3389/fhumd.2021.669030},
    urldate = {2026-07-09},
    journal = {Frontiers in Human Dynamics},
    author = {Hartwich, Franziska and Hollander, Cornelia and Johannmeyer, Daniela and Krems, Josef F.},
    month = jun,
    year = {2021},
    pages = {669030},
}

@article{taylor_reliable_2023,
    title = {Reliable and {Transparent} {In}-{Vehicle} {Agents} {Lead} to {Higher} {Behavioral} {Trust} in {Conditionally} {Automated} {Driving} {Systems}},
    volume = {14},
    issn = {1664-1078},
    doi = {10.3389/fpsyg.2023.1121622},
    urldate = {2025-06-15},
    journal = {Frontiers in Psychology},
    author = {Taylor, Skye and Wang, Manhua and Jeon, Myounghoon},
    month = may,
    year = {2023},
    pages = {1121622},
}

@article{kaufman_effects_2024,
    title = {Effects of multimodal explanations for autonomous driving on driving performance, cognitive load, expertise, confidence, and trust},
    volume = {14},
    copyright = {2024 The Author(s)},
    issn = {2045-2322},
    url = {https://www.nature.com/articles/s41598-024-62052-9},
    doi = {10.1038/s41598-024-62052-9},
    language = {en},
    number = {1},
    urldate = {2026-07-16},
    journal = {Scientific Reports},
    publisher = {Nature Publishing Group},
    author = {Kaufman, Robert and Costa, Jean and Kimani, Everlyne},
    month = jun,
    year = {2024},
    pages = {13061},
}

@article{faulGPower3Flexible2007,
  title = {G*{{Power}} 3: {{A}} Flexible Statistical Power Analysis Program for the Social, Behavioral, and Biomedical Sciences},
  shorttitle = {G*{{Power}} 3},
  author = {Faul, Franz and Erdfelder, Edgar and Lang, Albert-Georg and Buchner, Axel},
  year = 2007,
  month = may,
  journal = {Behavior Research Methods},
  volume = {39},
  number = {2},
  pages = {175--191},
  issn = {1554-351X, 1554-3528},
  doi = {10.3758/BF03193146},
  urldate = {2026-07-06},
  copyright = {http://www.springer.com/tdm},
  langid = {english}
}

@inproceedings{holthausen_situational_2020,
    address = {Virtual Event DC USA},
    title = {Situational {Trust} {Scale} for {Automated} {Driving} ({STS}-{AD}): {Development} and {Initial} {Validation}},
    isbn = {978-1-4503-8065-2},
    shorttitle = {Situational {Trust} {Scale} for {Automated} {Driving} ({STS}-{AD})},
    doi = {10.1145/3409120.3410637},
    urldate = {2026-04-28},
    booktitle = {12th {International} {Conference} on {Automotive} {User} {Interfaces} and {Interactive} {Vehicular} {Applications}},
    publisher = {ACM},
    author = {Holthausen, Brittany E. and Wintersberger, Philipp and Walker, Bruce N. and Riener, Andreas},
    month = sep,
    year = {2020},
    pages = {40--47},
}

@incollection{hart_development_1988,
    series = {Advances in {Psychology}},
    title = {Development of {NASA}-{TLX} ({Task} {Load} {Index}): {Results} of {Empirical} and {Theoretical} {Research}},
    volume = {52},
    issn = {0166-4115},
    doi = {10.1016/S0166-4115(08)62386-9},
    booktitle = {Human {Mental} {Workload}},
    publisher = {North-Holland},
    author = {Hart, Sandra G. and Staveland, Lowell E.},
    editor = {Hancock, Peter A. and Meshkati, Najmedin},
    year = {1988},
    pages = {139--183},
}

@article{cai_opendpsm_2023,
    title = {Open-{DPSM}: {An} {Open}-{Source} {Toolkit} for {Modeling} {Pupil} {Size} {Changes} to {Dynamic} {Visual} {Inputs}},
    volume = {56},
    issn = {1554-3528},
    shorttitle = {Open-{DPSM}},
    doi = {10.3758/s13428-023-02292-1},
    number = {6},
    urldate = {2026-05-13},
    journal = {Behavior Research Methods},
    author = {Cai, Yuqing and Strauch, Christoph and Van Der Stigchel, Stefan and Naber, Marnix},
    month = dec,
    year = {2023},
    pages = {5605--5621},
}

@article{rammstedt_measuring_2007,
    title = {Measuring {Personality} in {One} {Minute} or {Less}: {A} 10-{Item} {Short} {Version} of the {Big} {Five} {Inventory} in {English} and {German}},
    volume = {41},
    copyright = {https://www.elsevier.com/tdm/userlicense/1.0/},
    issn = {00926566},
    shorttitle = {Measuring {Personality} in {One} {Minute} or {Less}},
    doi = {10.1016/j.jrp.2006.02.001},
    number = {1},
    urldate = {2025-08-05},
    journal = {Journal of Research in Personality},
    author = {Rammstedt, Beatrice and John, Oliver P.},
    month = feb,
    year = {2007},
    pages = {203--212},
}

@inproceedings{gyevnar_people_2025,
    title = {People {Attribute} {Purpose} to {Autonomous} {Vehicles} {When} {Explaining} {Their} {Behavior}: {Insights} from {Cognitive} {Science} for {Explainable} {AI}},
    shorttitle = {People {Attribute} {Purpose} to {Autonomous} {Vehicles} {When} {Explaining} {Their} {Behavior}},
    doi = {10.1145/3706598.3713509},
    urldate = {2026-06-15},
    booktitle = {Proceedings of the 2025 {CHI} {Conference} on {Human} {Factors} in {Computing} {Systems}},
    author = {Gyevnar, Balint and Droop, Stephanie and Quillien, Tadeg and Cohen, Shay B. and Bramley, Neil R. and Lucas, Christopher G. and Albrecht, Stefano V.},
    month = apr,
    year = {2025},
    note = {\_eprint: 2403.08828},
    pages = {1--18},
}

@book{haladyna_developing_2013,
    edition = {0},
    title = {Developing and {Validating} {Test} {Items}},
    isbn = {978-1-136-96198-4},
    doi = {10.4324/9780203850381},
    urldate = {2026-05-17},
    publisher = {Routledge},
    author = {Haladyna, Thomas M. and Rodriguez, Michael C.},
    month = jul,
    year = {2013},
}

@book{Breznitz2013,
  title = {Cry Wolf},
  ISBN = {9781134923021},
  url = {http://dx.doi.org/10.4324/9780203781203},
  DOI = {10.4324/9780203781203},
  publisher = {Psychology Press},
  author = {Breznitz,  S.},
  year = {2013},
  month = May 
}

@article{avetisyan_investigating_2022,
    title = {Investigating {Explanations} in {Conditional} and {Highly} {Automated} {Driving}: {The} {Effects} of {Situation} {Awareness} and {Modality}},
    volume = {89},
    issn = {13698478},
    shorttitle = {Investigating {Explanations} in {Conditional} and {Highly} {Automated} {Driving}},
    doi = {10.1016/j.trf.2022.07.010},
    urldate = {2026-07-09},
    journal = {Transportation Research Part F: Traffic Psychology and Behaviour},
    author = {Avetisyan, Lilit and Ayoub, Jackie and Zhou, Feng},
    month = aug,
    year = {2022},
    pages = {456--466},
}

@inproceedings{forster_learning_2019,
    title = {Learning and {Development} of {Mental} {Models} during {Interactions} with {Driving} {Automation}: {A} {Simulator} {Study}},
    copyright = {http://rightsstatements.org/vocab/InC/1.0/},
    shorttitle = {Learning and {Development} of {Mental} {Models} during {Interactions} with {Driving} {Automation}},
    doi = {10.17077/drivingassessment.1724},
    urldate = {2026-07-09},
    booktitle = {Driving {Assessment} {Conference} 2019},
    publisher = {University of Iowa Libraries Publishing},
    author = {Forster, Yannick and Hergeth, Sebastian and Naujoks, Frederik and Beggiato, Matthias and Krems, Josef F and Keinath, Andreas},
    month = jun,
    year = {2019},
}

@article{beggiato_learning_2015,
    title = {Learning and {Development} of {Trust}, {Acceptance} and the {Mental} {Model} of {ACC}. {A} {Longitudinal} on-{Road} {Study}},
    volume = {35},
    issn = {13698478},
    doi = {10.1016/j.trf.2015.10.005},
    urldate = {2026-07-09},
    journal = {Transportation Research Part F: Traffic Psychology and Behaviour},
    author = {Beggiato, Matthias and Pereira, Marta and Petzoldt, Tibor and Krems, Josef},
    month = nov,
    year = {2015},
    pages = {75--84},
}

@article{horvitz2013attention,
  title={Attention-sensitive alerting},
  author={Horvitz, Eric J and Jacobs, Andy and Hovel, David},
  journal={arXiv preprint arXiv:1301.6707},
  year={2013}
}

@article{tekkesinoglu_advancing_2025,
    title = {Advancing {Explainable} {Autonomous} {Vehicle} {Systems}: {A} {Comprehensive} {Review} and {Research} {Roadmap}},
    volume = {14},
    shorttitle = {Advancing {Explainable} {Autonomous} {Vehicle} {Systems}},
    url = {https://dl.acm.org/doi/10.1145/3714478},
    doi = {10.1145/3714478},
    number = {3},
    urldate = {2026-07-23},
    journal = {ACM Transactions on Human-Robot Interaction},
    author = {Tekkesinoglu, Sule and Habibovic, Azra and Kunze, Lars},
    year = {2025},
    pages = {39:1--39:46},
}

@article{ekman_creating_2018,
    title = {Creating {Appropriate} {Trust} in {Automated} {Vehicle} {Systems}: {A} {Framework} for {HMI} {Design}},
    volume = {48},
    issn = {2168-2291},
    shorttitle = {Creating {Appropriate} {Trust} in {Automated} {Vehicle} {Systems}},
    url = {https://research.chalmers.se/en/publication/504286},
    doi = {10.1109/THMS.2017.2776209},
    language = {en},
    number = {1},
    urldate = {2026-07-23},
    journal = {IEEE Transactions on Human-Machine Systems},
    author = {Ekman, Fredrick and Johansson, Mikael and Sochor, Jana},
    year = {2018},
    pages = {95--101},
}

@article{tan_driver_2025,
    title = {Driver {Situation} {Awareness} for {Regaining} {Control} from {Conditionally} {Automated} {Vehicles}: {A} {Systematic} {Review} of {Empirical} {Studies}},
    volume = {67},
    issn = {0018-7208},
    shorttitle = {Driver {Situation} {Awareness} for {Regaining} {Control} from {Conditionally} {Automated} {Vehicles}},
    url = {https://pmc.ncbi.nlm.nih.gov/articles/PMC11874498/},
    doi = {10.1177/00187208241272071},
    number = {4},
    urldate = {2026-07-24},
    journal = {Human Factors},
    author = {Tan, Xiaomei and Zhang, Yiqi},
    month = apr,
    year = {2025},
    pages = {367--403},
}

@article{ngo_balancing_2025,
    title = {Balancing {AI} transparency: {Trust}, {Certainty}, and {Adoption}},
    issn = {0266-6669},
    shorttitle = {Balancing {AI} transparency},
    url = {https://doi.org/10.1177/02666669251346124},
    doi = {10.1177/02666669251346124},
    language = {EN},
    urldate = {2026-07-30},
    journal = {Information Development},
    publisher = {SAGE Publications Ltd},
    author = {Ngo, Vu Minh},
    month = may,
    year = {2025},
    pages = {02666669251346124},
}

@article{papenmeier_its_2022,
    title = {It’s {Complicated}: {The} {Relationship} between {User} {Trust}, {Model} {Accuracy} and {Explanations} in {AI}},
    volume = {29},
    issn = {1073-0516},
    shorttitle = {It’s {Complicated}},
    url = {https://dl.acm.org/doi/10.1145/3495013},
    doi = {10.1145/3495013},
    number = {4},
    urldate = {2026-07-30},
    journal = {ACM Transactions on Computer-Human Interaction (TOCHI)},
    author = {Papenmeier, Andrea and Kern, Dagmar and Englebienne, Gwenn and Seifert, Christin},
    year = {2022},
    pages = {35:1--35:33},
}

@inproceedings{kizilcec_how_2016,
    address = {New York, NY, USA},
    series = {{CHI} '16},
    title = {How {Much} {Information}? {Effects} of {Transparency} on {Trust} in an {Algorithmic} {Interface}},
    isbn = {978-1-4503-3362-7},
    shorttitle = {How {Much} {Information}?},
    url = {https://dl.acm.org/doi/10.1145/2858036.2858402},
    doi = {10.1145/2858036.2858402},
    urldate = {2026-07-30},
    booktitle = {Proceedings of the 2016 {CHI} {Conference} on {Human} {Factors} in {Computing} {Systems}},
    publisher = {Association for Computing Machinery},
    author = {Kizilcec, René F.},
    year = {2016},
    pages = {2390--2395},
}

@Article{lme4,
    title = {Fitting Linear Mixed-Effects Models Using {lme4}},
    author = {Douglas Bates and Martin M{\"a}chler and Ben Bolker and
      Steve Walker},
    journal = {Journal of Statistical Software},
    year = {2015},
    volume = {67},
    number = {1},
    pages = {1--48},
    doi = {10.18637/jss.v067.i01},
  }

@Manual{emmeans,
  title = {emmeans: Estimated Marginal Means, aka Least-Squares Means},
  author = {Russell V. Lenth and Julia Piaskowski},
  year = {2026},
  note = {R package version 2.0.4},
  url = {https://rvlenth.github.io/emmeans/},
}

@article{hales_one-tailed_2024,
    title = {One-tailed tests: {Let}'s do this (responsibly)},
    volume = {29},
    issn = {1939-1463},
    shorttitle = {One-tailed tests},
    doi = {10.1037/met0000610},
    language = {eng},
    number = {6},
    journal = {Psychological Methods},
    author = {Hales, Andrew H.},
    month = dec,
    year = {2024},
    pages = {1209--1218},
}

@article{manchon_how_2022,
    title = {How the initial level of trust in automated driving impacts drivers’ behaviour and early trust construction},
    volume = {86},
    issn = {1369-8478},
    url = {https://www.sciencedirect.com/science/article/pii/S1369847822000249},
    doi = {10.1016/j.trf.2022.02.006},
    urldate = {2026-08-02},
    journal = {Transportation Research Part F: Traffic Psychology and Behaviour},
    author = {Manchon, J. -B. and Bueno, Mercedes and Navarro, Jordan},
    month = apr,
    year = {2022},
    pages = {281--295},
}

@article{qu_understanding_2023,
    title = {Understanding trust calibration in automated driving: the effect of time, personality, and system warning design},
    volume = {66},
    issn = {0014-0139},
    shorttitle = {Understanding trust calibration in automated driving},
    url = {https://doi.org/10.1080/00140139.2023.2191907},
    doi = {10.1080/00140139.2023.2191907},
    number = {12},
    urldate = {2026-04-08},
    journal = {Ergonomics},
    publisher = {Taylor \& Francis},
    author = {Qu, Jianhong and Zhou, Ronggang and Zhang, Yaping and Ma, Qianli},
    month = dec,
    year = {2023},
    note = {\_eprint: https://doi.org/10.1080/00140139.2023.2191907},
    pages = {2165--2181},
}

@article{kraus_whats_2021,
    title = {What’s {Driving} {Me}? {Exploration} and {Validation} of a {Hierarchical} {Personality} {Model} for {Trust} in {Automated} {Driving}},
    volume = {63},
    issn = {0018-7208},
    shorttitle = {What’s {Driving} {Me}?},
    url = {https://doi.org/10.1177/0018720820922653},
    doi = {10.1177/0018720820922653},
    language = {EN},
    number = {6},
    urldate = {2026-08-02},
    journal = {Human Factors},
    publisher = {SAGE Publications Inc},
    author = {Kraus, Johannes and Scholz, David and Baumann, Martin},
    month = sep,
    year = {2021},
    pages = {1076--1105},
}

@article{hegner_automatic_2019,
    title = {In {Automatic} {We} {Trust}: {Investigating} the {Impact} of {Trust}, {Control}, {Personality} {Characteristics}, and {Extrinsic} and {Intrinsic} {Motivations} on the {Acceptance} of {Autonomous} {Vehicles}},
    volume = {35},
    issn = {1044-7318},
    shorttitle = {In {Automatic} {We} {Trust}},
    url = {https://doi.org/10.1080/10447318.2019.1572353},
    doi = {10.1080/10447318.2019.1572353},
    number = {19},
    urldate = {2026-08-02},
    journal = {International Journal of Human–Computer Interaction},
    publisher = {Taylor \& Francis},
    author = {Hegner, Sabrina M. and Beldad, Ardion D. and Brunswick, Gary J.},
    month = nov,
    year = {2019},
    pages = {1769--1780},
}

@article{li_personality_2020,
    title = {Personality {Openness} {Predicts} {Driver} {Trust} in {Automated} {Driving}},
    volume = {3},
    issn = {2096-4250, 2522-8765},
    doi = {10.1007/s42154-019-00086-w},
    number = {1},
    urldate = {2026-04-28},
    journal = {Automotive Innovation},
    author = {Li, Wenmin and Yao, Nailang and Shi, Yanwei and Nie, Weiran and Zhang, Yuhai and Li, Xiangrong and Liang, Jiawen and Chen, Fang and Gao, Zaifeng},
    month = mar,
    year = {2020},
    pages = {3--13},
}

@article{chien_relation_2016,
    title = {Relation between {Trust} {Attitudes} {Toward} {Automation}, {Hofstede}'s {Cultural} {Dimensions}, and {Big} {Five} {Personality} {Traits}},
    volume = {60},
    issn = {1071-1813, 2169-5067},
    doi = {10.1177/1541931213601192},
    number = {1},
    urldate = {2026-04-15},
    journal = {Proceedings of the Human Factors and Ergonomics Society Annual Meeting},
    author = {Chien, Shih-Yi and Sycara, Katia and Liu, Jyi-Shane and Kumru, Asiye},
    month = sep,
    year = {2016},
    pages = {841--845},
}

@article{harper_estimating_2016,
    title = {Estimating potential increases in travel with autonomous vehicles for the non-driving, elderly and people with travel-restrictive medical conditions},
    volume = {72},
    issn = {0968-090X},
    url = {https://www.sciencedirect.com/science/article/pii/S0968090X16301590},
    doi = {10.1016/j.trc.2016.09.003},
    urldate = {2026-08-02},
    journal = {Transportation Research Part C: Emerging Technologies},
    author = {Harper, Corey D. and Hendrickson, Chris T. and Mangones, Sonia and Samaras, Constantine},
    month = nov,
    year = {2016},
    pages = {1--9},
}

@article{choi_investigating_2015,
    title = {Investigating the {Importance} of {Trust} on {Adopting} an {Autonomous} {Vehicle}},
    volume = {31},
    issn = {1044-7318, 1532-7590},
    doi = {10.1080/10447318.2015.1070549},
    number = {10},
    urldate = {2025-08-28},
    journal = {International Journal of Human-Computer Interaction},
    author = {Choi, Jong Kyu and Ji, Yong Gu},
    month = oct,
    year = {2015},
    pages = {692--702},
}

@article{lu_can_2022,
    title = {Can we adapt to highly automated vehicles as passengers? {The} mediating effect of trust and situational awareness on role adaption moderated by automated driving style},
    volume = {90},
    issn = {1369-8478},
    shorttitle = {Can we adapt to highly automated vehicles as passengers?},
    url = {https://www.sciencedirect.com/science/article/pii/S1369847822001838},
    doi = {10.1016/j.trf.2022.08.011},
    urldate = {2026-08-03},
    journal = {Transportation Research Part F: Traffic Psychology and Behaviour},
    author = {Lu, Yufeng and Yi, Binlin and Song, Xiaolin and Zhao, Song and Wang, Jianqiang and Cao, Haotian},
    month = oct,
    year = {2022},
    pages = {269--286},
}

@article{walker_trust_2023,
    title = {Trust in {Automated} {Vehicles}: {Constructs}, {Psychological} {Processes}, and {Assessment}},
    volume = {14},
    issn = {1664-1078},
    shorttitle = {Trust in {Automated} {Vehicles}},
    doi = {10.3389/fpsyg.2023.1279271},
    urldate = {2025-06-15},
    journal = {Frontiers in Psychology},
    author = {Walker, Francesco and Forster, Yannick and Hergeth, Sebastian and Kraus, Johannes and Payre, William and Wintersberger, Philipp and Martens, Marieke},
    month = nov,
    year = {2023},
    pages = {1279271},
}

@inproceedings{ferronato_examination_2020,
    address = {Cham},
    title = {An {Examination} of {Dispositional} {Trust} in {Human} and {Autonomous} {System} {Interactions}},
    isbn = {978-3-030-49065-2},
    doi = {10.1007/978-3-030-49065-2_30},
    language = {en},
    booktitle = {Human-{Computer} {Interaction}. {Human} {Values} and {Quality} of {Life}},
    publisher = {Springer International Publishing},
    author = {Ferronato, Priscilla and Bashir, Masooda},
    editor = {Kurosu, Masaaki},
    year = {2020},
    pages = {420--435},
}

@article{naujoks2019towards,
  title={Towards guidelines and verification methods for automated vehicle HMIs},
  author={Naujoks, Frederik and Wiedemann, Katharina and Sch{\"o}mig, Nadja and Hergeth, Sebastian and Keinath, Andreas},
  journal={Transportation research part F: traffic psychology and behaviour},
  volume={60},
  pages={121--136},
  year={2019},
  publisher={Elsevier}
}

@article{braun_using_2006,
    title = {Using thematic analysis in psychology},
    volume = {3},
    issn = {1478-0887},
    url = {https://doi.org/10.1191/1478088706qp063oa},
    doi = {10.1191/1478088706qp063oa},
    number = {2},
    urldate = {2026-08-05},
    journal = {Qualitative Research in Psychology},
    publisher = {Routledge},
    author = {Braun, Virginia and Clarke, Victoria},
    month = jan,
    year = {2006},
    note = {\_eprint: https://doi.org/10.1191/1478088706qp063oa},
    pages = {77--101},
}

@misc{elevenlabs2026,
  author       = {{ElevenLabs}},
  title        = {ElevenLabs AI Voice Platform},
  year         = {2026},
  howpublished = {\url{https://elevenlabs.io/}},
  note         = {Accessed: 2026-08-06}
}

@misc{unity,
  author = {{Unity Technologies}},
  title = {Unity},
  version = {2022.3.5f1 LTS},
  year = {2023},
  url = {https://unity.com/},
  note = {Game development platform},
}

@inproceedings{bazilinskyy2020coupled,
  title={Coupled simulator for research on the interaction between pedestrians and (automated) vehicles},
  author={Bazilinskyy, Pavlo and Kooijman, Lars and Dodou, Dimitra and De Winter, J. C. F.},
  booktitle={Proceedings of Driving Simulation Conference (DSC)},
  year={2020},
  address={Antibes, France},
  publisher={Driving Simulation Association}
}

@article{schmitt_role_2023,
    title = {The {Role} of {AI}-{Based} {Artifacts}' {Voice} {Capabilities} for {Agency} {Attribution}},
    volume = {24},
    issn = {15369323},
    doi = {10.17705/1jais.00827},
    number = {4},
    urldate = {2026-03-31},
    journal = {Journal of the Association for Information Systems},
    author = {Schmitt, Anuschka and {Institute of Information Management, University of St.Gallen} and Zierau, Naim and {Institute of Information Management, University of St.Gallen} and Janson, Andreas and {Institute of Information Management, University of St.Gallen} and Leimeister, Jan Marco and {Institute of Information Management, University of St.Gallen}},
    year = {2023},
    pages = {980--1004},
}

@misc{audacityteamAudacityFreeAudio2026,
  title = {Audacity: {{Free}} Audio Editor and Recorder},
  author = {{Audacity Team}},
  year = 2026
}

@article{marquart_review_2015,
	series = {6th {International} {Conference} on {Applied} {Human} {Factors} and {Ergonomics} ({AHFE} 2015) and the {Affiliated} {Conferences}, {AHFE} 2015},
	title = {Review of {Eye}-related {Measures} of {Drivers}’ {Mental} {Workload}},
	volume = {3},
	issn = {2351-9789},
	url = {https://www.sciencedirect.com/science/article/pii/S2351978915007842},
	doi = {10.1016/j.promfg.2015.07.783},
	urldate = {2026-08-06},
	journal = {Procedia Manufacturing},
	author = {Marquart, Gerhard and Cabrall, Christopher and de Winter, Joost},
	month = jan,
	year = {2015},
	pages = {2854--2861},
}

@article{wang_modeling_2026,
	title = {Modeling {Driving} {Safety} {Under} {Multiple} {Potential} {Hazard} {Warnings}: {Cry} {Wolf} {Effect} and {Behavioral} {Adaptation} {Moderated} by {Hazard} {Type}},
	volume = {0},
	issn = {1044-7318},
	shorttitle = {Modeling {Driving} {Safety} {Under} {Multiple} {Potential} {Hazard} {Warnings}},
	url = {https://doi.org/10.1080/10447318.2026.2625957},
	doi = {10.1080/10447318.2026.2625957},
	number = {0},
	urldate = {2026-08-18},
	journal = {International Journal of Human–Computer Interaction},
	publisher = {Taylor \& Francis},
	author = {Wang, Xu and Guo, Lie and Xu, Linli and Ge, Pingshu and Guan, Longxin and Yuan, Renxiang},
	month = feb,
	year = {2026},
	pages = {1--32},
}

@article{zhang_what_2021,
    title = {What and {When} to {Explain}? {A} {Survey} of the {Impact} of {Explanation} on {Attitudes} {Toward} {Adopting} {Automated} {Vehicles}},
    volume = {9},
    copyright = {https://creativecommons.org/licenses/by/4.0/legalcode},
    issn = {2169-3536},
    shorttitle = {What and {When} to {Explain}?},
    url = {https://ieeexplore.ieee.org/document/9625923/},
    doi = {10.1109/ACCESS.2021.3130489},
    urldate = {2026-04-09},
    journal = {IEEE Access},
    author = {Zhang, Qiaoning and Yang, X. Jessie and Robert, Lionel P.},
    year = {2021},
    pages = {159533--159540},
}

@article{Ebel.Forces.2023,
  title = {On the Forces of Driver Distraction: {{Explainable}} Predictions for the Visual Demand of in-Vehicle Touchscreen Interactions},
  shorttitle = {On the Forces of Driver Distraction},
  author = {Ebel, Patrick and Lingenfelder, Christoph and Vogelsang, Andreas},
  date = {2023-04},
  journaltitle = {Accident Analysis \& Prevention},
  shortjournal = {Accid. Anal. Prev.},
  volume = {183},
  pages = {106956},
  issn = {00014575},
  doi = {10.1016/j.aap.2023.106956},
  url = {https://linkinghub.elsevier.com/retrieve/pii/S0001457523000039},
  urldate = {2023-01-23},
  langid = {english}
}

@inproceedings{Ebel.Regulation.2022,
  title = {How {{Do Drivers Self-Regulate}} Their {{Secondary Task Engagements}}? {{The Effect}} of {{Driving Automation}} on {{Touchscreen Interactions}} and {{Glance Behavior}}},
  shorttitle = {How {{Do Drivers Self-Regulate}} Their {{Secondary Task Engagements}}?},
  booktitle = {Proceedings of the 14th {{International Conference}} on {{Automotive User Interfaces}} and {{Interactive Vehicular Applications}}},
  author = {Ebel, Patrick and Berger, Moritz and Lingenfelder, Christoph and Vogelsang, Andreas},
  date = {2022-09-17},
  pages = {263--273},
  publisher = {ACM},
  location = {Seoul Republic of Korea},
  doi = {10.1145/3543174.3545173},
  url = {https://dl.acm.org/doi/10.1145/3543174.3545173},
  urldate = {2023-02-01},
  eventtitle = {{{AutomotiveUI}} '22: 14th {{International Conference}} on {{Automotive User Interfaces}} and {{Interactive Vehicular Applications}}},
  isbn = {978-1-4503-9415-4},
  langid = {english}
}

@online{jokinen_predicting_2025,
  title = {Predicting {{Multitasking}} in {{Manual}} and {{Automated Driving}} with {{Optimal Supervisory Control}}},
  author = {Jokinen, Jussi and Ebel, Patrick and Kujala, Tuomo},
  date = {2025-03-23},
  eprint = {2503.17993},
  eprinttype = {arXiv},
  eprintclass = {cs},
  doi = {10.48550/arXiv.2503.17993},
  url = {http://arxiv.org/abs/2503.17993},
  urldate = {2025-07-23},
  pubstate = {prepublished}
}

@inproceedings{lorenz_visual_2025,
  title = {Visual {{Sampling Behavior Does}} Not {{Explain Risk Perception}}: {{A Data-Driven xAI Investigation}}},
  shorttitle = {Visual {{Sampling Behavior Does}} Not {{Explain Risk Perception}}},
  booktitle = {Proceedings of the 17th {{International Conference}} on {{Automotive User Interfaces}} and {{Interactive Vehicular Applications}}},
  author = {Lorenz, Martin and Hilbert, Jan and Michael Markus Peter, Philipp Asteriou and Wintersberger, Philipp and Ebel, Patrick},
  date = {2025-09-21},
  pages = {80--91},
  publisher = {ACM},
  location = {Brisbane Australia},
  doi = {10.1145/3744333.3747810},
  url = {https://dl.acm.org/doi/10.1145/3744333.3747810},
  urldate = {2025-12-10},
  eventtitle = {{{AutomotiveUI}} '25: 17th {{International Conference}} on {{Automotive User Interfaces}} and {{Interactive Vehicular Applications}}},
  isbn = {979-8-4007-2013-0},
  langid = {english}
}

@article{ebel_multitasking_2023,
  title = {Multitasking {{While Driving}}: {{How Drivers Self-Regulate Their Interaction}} with {{In-Vehicle Touchscreens}} in {{Automated Driving}}},
  shorttitle = {Multitasking {{While Driving}}},
  author = {Ebel, Patrick and Lingenfelder, Christoph and Vogelsang, Andreas},
  year = 2023,
  month = jun,
  journal = {International Journal of Human--Computer Interaction},
  pages = {1--18},
  issn = {1044-7318, 1532-7590},
  doi = {10.1080/10447318.2023.2215634},
  urldate = {2023-08-09},
  langid = {english}
}

@article{hilbert_drivers_2026,
  title = {How Do Drivers Interact with In-Vehicle Information Systems in Everyday Driving? {{Evidence}} from Large-Scale Naturalistic Data},
  author = {Hilbert, Jan and Sevcenko, Natalia and Ebel, Patrick},
  year = 2026,
  journal = {Transportation Research Part F: Traffic Psychology and Behaviour},
  volume = {121},
  pages = {103669},
  issn = {1369-8478},
  doi = {10.1016/j.trf.2026.103669}
}

@article{Himmels02122025,
author = {Chantal Himmels and Claudia Buchner and Jan Schmitz and Arben Parduzi and Andreas Riener},
title = {Validity of Driver Assistance Systems in Driving Simulators: A Comparative Study of Real-World Driving and Two Simulator Environments},
journal = {International Journal of Human–Computer Interaction},
volume = {41},
number = {23},
pages = {15197--15214},
year = {2025},
publisher = {Taylor \& Francis},
doi = {10.1080/10447318.2025.2495120},
URL = {https://doi.org/10.1080/10447318.2025.2495120},


}

@article{cooper_age-related_2020,
    title = {Age-{Related} {Differences} in the {Cognitive}, {Visual}, and {Temporal} {Demands} of {In}-{Vehicle} {Information} {Systems}},
    volume = {11},
    issn = {1664-1078},
    url = {https://www.frontiersin.org/journals/psychology/articles/10.3389/fpsyg.2020.01154/full},
    doi = {10.3389/fpsyg.2020.01154},
    language = {English},
    urldate = {2026-08-20},
    journal = {Frontiers in Psychology},
    publisher = {Frontiers},
    author = {Cooper, Joel M. and Wheatley, Camille L. and McCarty, Madeleine M. and Motzkus, Conner J. and Lopes, Clara L. and Erickson, Gus G. and Baucom, Brian R. W. and Horrey, William J. and Strayer, David L.},
    month = jun,
    year = {2020},
}

@article{liu_understanding_2025,
  title = {Understanding perceived ride safety and trust formation in robotaxi services under day and night conditions},
  volume = {15},
  copyright = {2025 The Author(s)},
  issn = {2045-2322},
  url = {https://www.nature.com/articles/s41598-025-25722-w},
  doi = {10.1038/s41598-025-25722-w},
  language = {en},
  number = {1},
  urldate = {2026-11-04},
  journal = {Scientific Reports},
  author = {Liu, YuanXiong and Li, Hanxi and Pan, Younghwan},
  month = nov,
  year = {2025},
  pages = {41798},
}

@article{arabian_how_2026,
  title = {How does the anthropomorphism of automated vehicles shape human trust? {A} systematic review and meta-analysis},
  volume = {121},
  issn = {1369-8478},
  shorttitle = {How does the anthropomorphism of automated vehicles shape human trust?},
  url = {https://www.sciencedirect.com/science/article/pii/S1369847826002159},
  doi = {10.1016/j.trf.2026.103720},
  urldate = {2026-11-04},
  journal = {Transportation Research Part F: Traffic Psychology and Behaviour},
  author = {Arabian, Ali and Mosaferchi, Saeedeh and Mortezapour, Alireza and Colley, Mark and Navarro, Jordan and Goodridge, Courtney M. and Oviedo-Trespalacios, Oscar and Vitiello, Giuliana and Naddeo, Alessandro},
  month = jul,
  year = {2026},
  pages = {103720},
}

@inproceedings{mosaferchi_av-tlx_2025,
  address = {Cham},
  title = {{AV}-{TLX} for {Measuring} ({Mental}) {Workload} {While} {Driving} {Avs}: {Born} from {NASA}-{TLX} but {Developed} for the {Era} of {Automated} {Vehicles}},
  isbn = {978-3-031-92689-1},
  shorttitle = {{AV}-{TLX} for {Measuring} ({Mental}) {Workload} {While} {Driving} {Avs}},
  doi = {10.1007/978-3-031-92689-1_4},
  language = {en},
  booktitle = {{HCI} in {Mobility}, {Transport}, and {Automotive} {Systems}},
  publisher = {Springer Nature Switzerland},
  author = {Mosaferchi, Saeedeh and Mortezapour, Alireza and Liebherr, Magnus and Villecco, Francesco and Naddeo, Alessandro},
  editor = {Krömker, Heidi},
  year = {2025},
  pages = {59--75},
}

\appendix

\section{Adaptations to the Preregistered Study Plan}
\label{preregistration_changes}

While the overall study design and all hypotheses remained unchanged from the initial preregistration, we made few minor adaptations to the preregistered plan. We document these changes and their respective justifications below to ensure full transparency.

\begin{itemize}

    \item \textbf{RQ2:}
    System understanding was added as a third outcome dimension alongside trust and mental workload. Understanding represents a central intended outcome of explanations that was not explicitly captured in the original formulation of RQ2. This addition aligns the research question with measures that were already part of the study analysis description of the preregistration.
    
    \item \textbf{RQ3:}
    The preregistration specified a cluster analysis of participants' dispositional profiles. Given the sample size, we instead use linear mixed-effects models with dispositional and demographic factors as moderators. This directly tests moderation while avoiding potentially unstable clusters from a small sample.
    
    \item \textbf{RQ4:}
    In the preregistration, we specified a repeated-measures ANOVA to examine changes with repeated exposure to the system. Instead, we used linear mixed-effects models to jointly model the explanation condition and accumulated driving experience and to test their interaction while accounting for participant-level variability.

    \item \textbf{Terminology:}
    Terminology was updated where appropriate to align with terms commonly used in the literature and reduce ambiguity. In particular, the preregistered terms \textit{proactive} and \textit{on-demand} were replaced by \textit{push} and \textit{pull}, respectively.

\end{itemize}

\newpage
\section{Supplementary Results}
\label{app:supplementary_results}

\subsection{Tables}
\begin{table}[h]
  \centering
  \caption{Demographic data of the sample (N = 29).}
  \label{tab:descriptives_study_sample}
  \begin{tabular}{@{}lcccc@{}}
    \toprule
    Gender [\%] & Female & Male & Diverse & \\
                & 48.3\% & 48.3\% & 3.4\% & \\
    \midrule
    Age [years] & \textit{M} & \textit{SD} & \textit{Min} & \textit{Max} \\
                & 29.83 & 8.12 & 23 & 54 \\
    \midrule
    Driver's Licence [\%] & Yes & No & & \\
                          & 79.3\% & 20.7\% & & \\
    \midrule
    Driving Frequency [\%] & Daily & Weekly & Rarely & Never \\
                           & 3.4\% & 3.4\% & 72.4\% & 20.7\% \\
    \midrule
    \shortstack[l]{Autom. Familiarity [1--7]}
      & \textit{M} & \textit{SD} & \textit{Min} & \textit{Max} \\
      & 2.83 & 1.79 & 1 & 7 \\
    \bottomrule
  \end{tabular}
\end{table}

\begin{table}[h]
\centering
\caption{Pairwise contrasts from the supplementary linear mixed-effects
models controlling for route and presentation order. Following the Preregistration, p-values are for one-sided tests and Holm-adjusted within each outcome.}
\label{tab:lmm_pairwise_contrasts}
\begin{tabular}{lrcrr}
\toprule
Contrast & Estimate & 95\% CI & $t$ & $p_{\mathrm{Holm}}$ \\
\midrule

\multicolumn{5}{l}{Trust} \\
\quad Pull -- Baseline & $0.27^{*}$ & $[0.074,\ 0.48]$ & $2.74$ & $0.0126$ \\
\quad Push -- Baseline & $0.063$ & $[-0.14,\ 0.26]$ & $0.63$ & $0.2654$ \\
\quad Pull -- Push     & $0.21^{*}$ & $[0.010,\ 0.41]$ & $2.11$ & $0.0398$ \\
\addlinespace

\multicolumn{5}{l}{System understanding} \\
\quad Pull -- Baseline & $0.44^{***}$ & $[0.23,\ 0.65]$ & $4.25$ & $<0.0001$ \\
\quad Push -- Baseline & $0.47^{***}$ & $[0.26,\ 0.68]$ & $4.49$ & $<0.0001$ \\
\quad Pull -- Push     & $-0.025$ & $[-0.23,\ 0.18]$ & $-0.24$ & $0.5951$ \\
\addlinespace

\multicolumn{5}{l}{Mental workload (NASA-TLX)} \\
\quad Pull -- Baseline & $0.51$ & $[-0.66,\ 1.68]$ & $0.87$ & $1.00$ \\
\quad Push -- Baseline & $0.37$ & $[-0.81,\ 1.54]$ & $0.63$ & $1.00$ \\
\quad Pull -- Push     & $0.14$ & $[-1.029,\ 1.31]$ & $0.24$ & $1.00$ \\
\bottomrule
\end{tabular}

\footnotesize
$^{\boldsymbol{\cdot}}p<0.1$, $^{*}p<0.05$, $^{**}p<0.01$, $^{***}p<0.001$.
\end{table}

\begin{table}
\centering
\caption{Linear mixed-effects model predicting system understanding. The final model was obtained through the model selection procedure described in \autoref{measures_and_analysis}.}
\label{tab:lmm_understanding}
\small
\begin{tabular}{lrcrr}
\toprule
Predictor & $\beta$ & 95\% CI & $t$ & $p$ \\
\midrule
Intercept & $6.11^{***}$ & $[5.93,\ 6.30]$ & $66.55$ & $<0.001$ \\

Push explanation & & & & \\
\quad Pull explanation & $-0.033$ & $[-0.25,\ 0.18]$ & $-0.31$ & $0.76$ \\
\quad No explanation & $-0.47^{***}$ & $[-0.68,\ -0.26]$ & $-4.40$ & $<0.001$ \\

Age & $0.16^{\boldsymbol{\cdot}}$ & $[-0.026,\ 0.35]$ & $1.72$ & $0.090$ \\
\enspace Pull $\times$ Age & $-0.11$ & $[-0.33,\ 0.11]$ & $-1.00$ & $0.32$ \\
\enspace No expl. $\times$ Age & $-0.27^{*}$ & $[-0.49,\ -0.054]$ & $-2.50$ & $0.015$ \\

Driving Frequency & $0.14^{\boldsymbol{\cdot}}$ & $[-0.0044,\ 0.28]$ & $1.99$ & $0.057$ \\

\midrule
Rand. intercept var. & $0.079$ & & & \\
Residual var. & $0.17$ & & & \\
\bottomrule
\end{tabular}

\footnotesize
$^{\boldsymbol{\cdot}}p<0.1$, $^{*}p<0.05$, $^{**}p<0.01$, $^{***}p<0.001$.
\end{table}

\begin{table}
\centering
\caption{Linear mixed-effects model predicting perceived mental workload
(NASA-TLX). The final model was obtained through the model selection
procedure described in \autoref{measures_and_analysis}.}
\label{tab:lmm_workload}
\small
\begin{tabular}{lrcrr}
\toprule
Predictor & $\beta$ & 95\% CI & $t$ & $p$ \\
\midrule
Intercept & $4.64^{***}$ & $[3.34,\ 5.59]$ & 7.17 & $<0.001$ \\

Push explanation & & & & \\
\quad Pull explanation & $0.10 $& $[-1.00,\ 1.21]$ & $0.19$ & $0.85$ \\
\quad No explanation & $-0.39$ & $[-1.49,\ 0.71]$ & $-0.71$ & $0.48$ \\

Openness & $0.030$ & $[-1.36,\ 1.42]$ & $0.043$ & $0.97$ \\
\enspace Pull $\times$ Openness & $0.16$ & $[-0.96,\ 1.28]$ & $0.29$ & $0.78$ \\
\enspace No expl. $\times$ Openness & $-1.12^{\boldsymbol{\cdot}}$ & $[-2.24,\ 0.0054]$ & $-2.00$ & $0.051$ \\

Age & $-1.16^{\boldsymbol{\cdot}}$ & $[-2.37,\ 0.044]$ & -1.99 & 0.058 \\
Techn. Readiness & $-1.22^{\boldsymbol{\cdot}}$ & $[-2.47,\ 0.025]$ & $-2.02$ & $0.054$ \\

\midrule
Rand. intercept var. & $7.79$ & & & \\
Residual var. & $4.38$ & & & \\
\bottomrule
\end{tabular}

\footnotesize
$^{\boldsymbol{\cdot}}p<0.1$, $^{*}p<0.05$, $^{**}p<0.01$, $^{***}p<0.001$.
\end{table}

\newpage
\subsection{Figures}

\begin{figure}[H]
    \centering
    \includegraphics[width=0.75\linewidth]{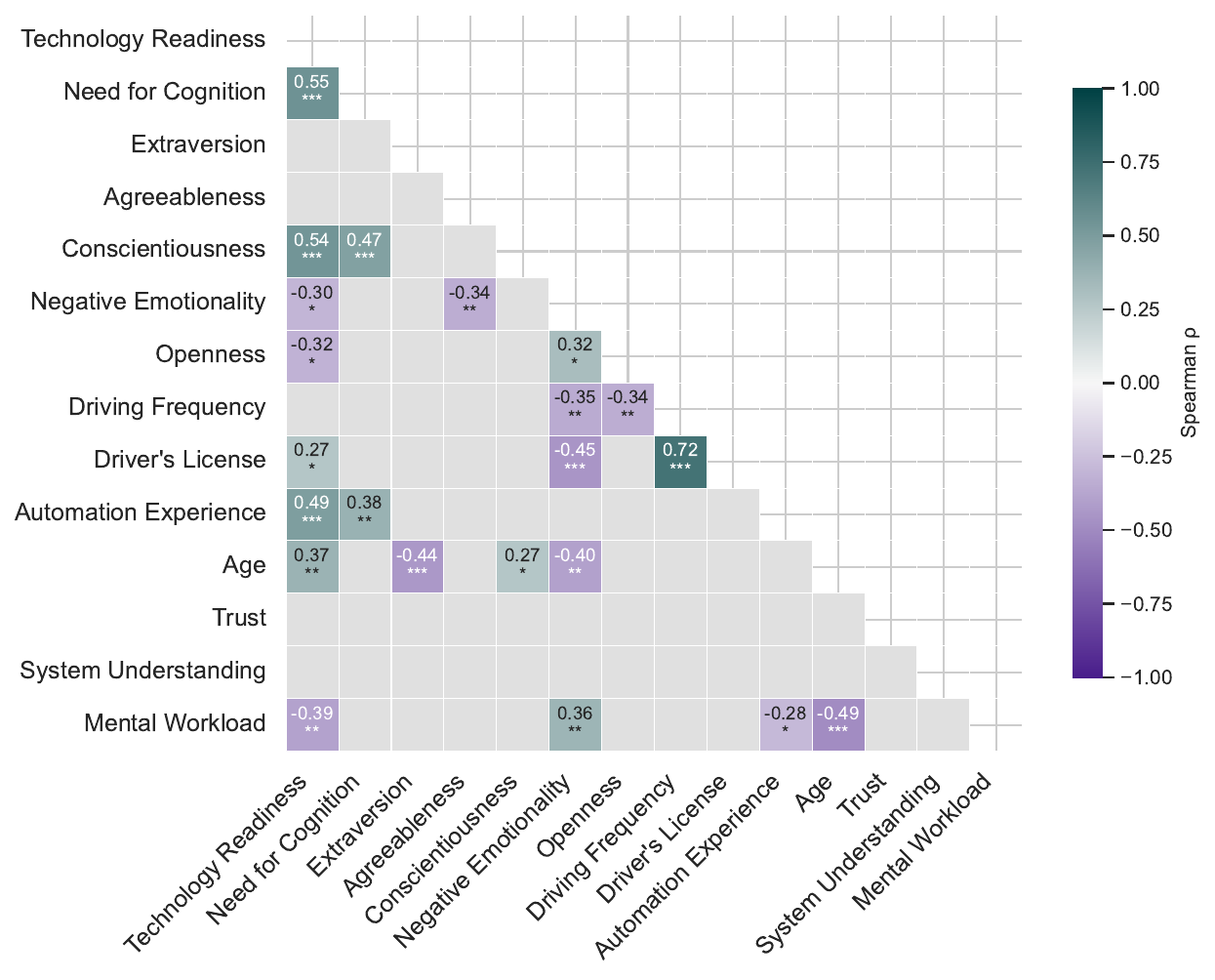}
    \caption{Spearman correlation matrix of demographic, dispositional, and outcome variables. p-values are adjusted for multiple comparisons using the Benjamini--Hochberg false discovery rate correction.}
    \Description{A heatmap shows significant positive correlations in teal and significant negative correlations in purple. Nonsignificant cells are gray. The strongest positive correlation is between driving frequency and driver's license status (0.72). The strongest negative correlation is between age and mental workload (-0.49).}
    \label{fig:correlation_heatmap}
\end{figure}

\begin{figure}[H]
    \centering
    \includegraphics[width=\linewidth]{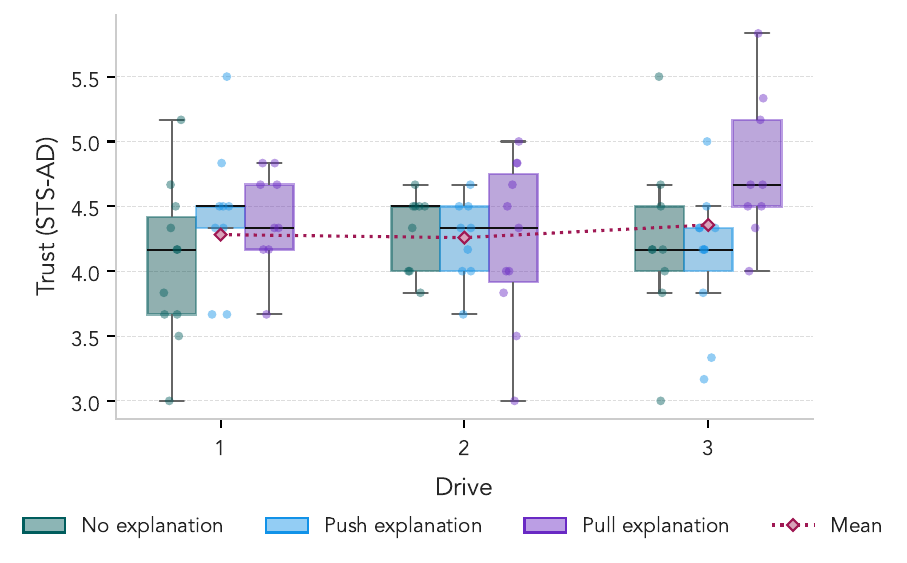}
    \caption{Situational trust across the number of experiment drives (5 minutes each) by explanation condition. The dotted red line indicates mean trust across conditions for each drive. There is no evidence for significant effects of repeated exposure.}
    \Description{Each drive has three boxplots with mean individual trust scores overlaid as dots. Mean trust across conditions stays near 4.3 for all three drives.}
    \label{fig:trust_order}
\end{figure}

\end{document}